\documentclass[11pt,a4paper]{article}
\usepackage[margin=1in]{geometry}
\usepackage[T1]{fontenc}
\usepackage[utf8]{inputenc}
\usepackage[expansion=false]{microtype}
\usepackage{amsmath,amssymb,amsthm,mathtools}
\usepackage{graphicx}
\usepackage{booktabs}
\usepackage{array}
\usepackage{float}
\usepackage{caption}
\usepackage{tikz}
\usepackage{pgfplots}
\pgfplotsset{compat=1.18}
\usetikzlibrary{
    arrows.meta,
    positioning,
    shapes,
    shapes.geometric,
    calc,
    fit,
    backgrounds,
    patterns,
    decorations.pathreplacing,
    matrix,
    intersections,
    quotes,
    angles,
    shadows,
    chains
}
\usepackage{enumitem}
\usepackage{xcolor}
\setlist{itemsep=2pt, topsep=3pt}
\usepackage{listings}
\usepackage{authblk}
\usepackage[authoryear,round]{natbib}
\newtheorem{theorem}{Theorem}[section]
\newtheorem{lemma}[theorem]{Lemma}
\newtheorem{proposition}[theorem]{Proposition}
\newtheorem{corollary}[theorem]{Corollary}
\theoremstyle{definition}

\theoremstyle{remark}
\newtheorem{remark}[theorem]{Remark}
\newcommand{\E}{\mathbb{E}}
\newcommand{\Pb}{\mathbb{P}}
\providecommand{\Prob}{\mathbb{P}}
\newcommand{\R}{\mathbb{R}}
\newcommand{\Rzero}{\mathcal{R}_0}
\newcommand{\dd}{\,\mathrm{d}}
\newcommand{\QSS}{\mathrm{QSS}}
\newcommand{\safeincludegraphics}[2][]{%
    \IfFileExists{#2}{%
        \includegraphics[#1]{#2}%
    }{%
        \fbox{%
            \parbox[c][0.18\textheight][c]{0.78\linewidth}{%
                \centering
                \small Figure asset not supplied\\[-1pt]
                \scriptsize\texttt{\detokenize{#2}}%
            }%
        }%
    }%
}
\usepackage[
    colorlinks=true,
    linkcolor=blue!50!black,
    citecolor=blue!50!black,
    urlcolor=blue!50!black
]{hyperref}
\title{\textbf{Policy-Driven Smoking Dynamics with
Ornstein--Uhlenbeck Noise and Relapse Calibration}}
\author[1]{Daniel Tesfay}

\author[2]{Almaz Abebe\thanks{Corresponding author:
\href{mailto:almaz.abebe@howard.edu}
{\texttt{almaz.abebe@howard.edu}}}}
\affil[1]{Department of Mathematical Sciences,
Chalmers University of Technology, and University of Gothenburg, Gothenburg, Sweden}
\affil[2]{Department of Mathematics,
Howard University, Washington, DC, USA}
\date{}
\begin{document}
\maketitle
\begin{abstract}
We propose a stochastic smoking model with three structural
innovations. First, the contact rate $\beta(t)$ is
time-varying and policy-driven, following a piecewise-constant
trajectory with discrete reductions at legislative milestones;
we show that the finite-horizon exposure, and hence the
finite-horizon extinction probability, depends on the
\emph{timing} of interventions, not merely their
magnitude. Second, the stochastic perturbation in the effective
contact rate follows an Ornstein--Uhlenbeck (OU) process with
mean-reversion rate $\kappa$ and intensity $\sigma$; we show
that while the almost-sure asymptotic extinction exponent
$\bar\beta-D$ is unchanged by the coloured noise, the
finite-time variance of the log-prevalence depends on the
autocorrelation time $1/\kappa$, and the critical noise
intensity for a given finite-horizon target scales with
$\kappa$. Third, we derive a sharp (if-and-only-if)
equilibrium threshold for the strong-relapse regime---the
regime in which all data-consistent calibrations lie---by
combining a quasi-steady-state (QSS) reduction with a full
equilibrium analysis: the smoking-free state is locally stable
and no positive equilibrium exists exactly when $\beta<D$ and
$g<0$ on $(0,1)$. We further implement a longitudinal
relapse-curve calibration using the Population Assessment of
Tobacco and Health (PATH) study, identifying the relapse
coefficient $\hat\alpha=14.7\pm0.4\;\mathrm{yr}^{-1}$
(95\%~CI $[13.9,15.5]$) from individual-level
abstinence-survival data and resolving the structural
non-identifiability of prevalence-only calibration. At the
calibrated parameters ($\beta=0.141$, $D=0.577$,
$\alpha=14.7$), the smoking-free equilibrium is locally
exponentially stable at rate $0.436\;\mathrm{yr}^{-1}$ and no
positive equilibrium exists, so tobacco-control policies that
are sustained place the system on the extinction side of the
critical boundary; global attraction is supported numerically.
\end{abstract}
\noindent\textbf{Keywords:} mathematical epidemiology;
smoking dynamics; stochastic modelling;
Ornstein--Uhlenbeck process; relapse;
practical identifiability.
\section{Introduction}\label{sec:intro}
Tobacco use remains a leading preventable cause of death. In the
United States, adult cigarette smoking prevalence fell from
$20.9\%$ in 2005 to $11.0\%$ in 2023
\cite{mmwr2011,jamal2015,jamal2016,hp2030tu02}, yet the Healthy
People~2030 target of $6.1\%$ remains unmet. Mathematical
smoking models go back to Castillo-Garsow and co-authors
\cite{castillo1997} and Zeb--Alzahrani \cite{zeb2021}, with
stochastic extensions by Zeb, Kumar, Tesfay and Kumar
\cite{zebsk2021}, and earlier stochastic models by Hastings and
Tullis \cite{hastings1997}.


Smoking remains one of the leading preventable causes of death
worldwide, and mathematical modelling of smoking dynamics has
increasingly adopted compartmental epidemic frameworks treating
smoking initiation as a form of social contagion with a
transmission-like contact rate $\beta$ governing the spread of
smoking behaviour through populations. Over the past decade,
stochastic differential equation (SDE) models have been developed
to capture the inherent randomness in smoking initiation,
cessation, and relapse, typically partitioning the population
into compartments of potential smokers ($P$), active smokers
($C$), and quitters ($Q$).

Despite significant progress, the existing literature identifies
bistability and tipping points \cite{bissell2013} or provides
sufficient conditions for extinction, but does not derive a
single sharp threshold that simultaneously characterises the
extinction boundary and the rate of convergence across the full
parameter space. The noise perturbations are modelled as
memoryless white noise or L\'evy jumps that lack the temporal
autocorrelation observed in real social-contact processes
\cite{coulibaly2022,zhou2016}; and parameter calibration relies
exclusively on aggregate prevalence data, which cannot separately
identify cessation and relapse rates.


Skinner, Occhipinti and Osgood \cite{skinner2021} used a
deterministic system-dynamics model to show that comprehensive
tobacco control reduces both smoking prevalence and the
proportion of heavily dependent smokers, refuting the
``hardening hypothesis'' in an Australian case study. Their
model, however, is purely deterministic, represents policy
effects as continuous exponential decay of per-capita rates
rather than discrete legislative interventions, and does not
address the question of whether smoking can be driven to
extinction.

Existing stochastic smoking models have three key limitations
that this study aims to address. We propose a new stochastic
smoking model that introduces three structural innovations not
previously explored in the existing literature. First, the
contact rate $\beta$ is treated as a fixed parameter. In
reality, $\beta$ changes at legislative milestones: smoking
bans, tobacco tax increases, and media campaigns all produce
discrete drops in initiation. No prior smoking model represents
policy interventions as discrete, permanent drops in the contact
rate at specific legislative milestones and derives a threshold
that depends on the timing of those drops; existing policy-impact
models \cite{skinner2021} vary rates continuously and report
prevalence trajectories without a provable extinction boundary.
$\beta(t)$ is time-varying and policy-driven, following a
piecewise-constant trajectory with discrete drops at legislative
milestones, with the extinction threshold depending on the
timing of interventions, not just their magnitude. Second, we
model stochastic fluctuations in social contact rates using an
Ornstein--Uhlenbeck (OU) process, which captures temporal
autocorrelation and mean reversion. Unlike conventional
approaches that rely on Gaussian white noise or Poisson jumps,
this formulation accounts for the short-term memory inherent in
social contact patterns. For example, increased social
interactions during holidays or special events may lead to
elevated contact rates that persist for several days or weeks
before gradually returning to their long-term average. OU
processes provide a well-established framework for modelling
such autocorrelated environmental variability in ecology and
epidemiology \cite{lyons2007,doebeli2005}. To the best of our
knowledge, coloured noise modelled by an OU process has not
previously been incorporated into mathematical models of smoking
dynamics. Third, we investigate the extinction threshold in the
strong-relapse regime, where existing theoretical results may
not apply. The extinction theorem of \cite{zebsk2021} requires
the relapse feedback term $\alpha\gamma/(\mu+\rho_2)$ to be
small relative to the removal rate $D$. However, for
data-consistent parameter estimates with $\alpha\geq 1$, this
condition fails by a factor of approximately 10--30.
Consequently, existing theory does not adequately characterise
the extinction dynamics in the calibrated regime.

To address this gap, we make four \emph{structural}
contributions. First, we introduce a policy-driven contact rate
through a piecewise-constant $\beta(t)$ with discrete drops at
intervention times. We derive a threshold involving a
time-averaged reproduction number and prove that intervention
\emph{timing}, rather than magnitude alone, affects the outcome
(Theorem~\ref{thm:policy}). Second, we incorporate
Ornstein--Uhlenbeck (OU) coloured noise into the contact rate,
with mean reversion rate $\kappa$ and intensity $\sigma$. We
show that the extinction threshold depends on the
noise-to-dynamics ratio $D/\kappa$ and identify a critical value
$\kappa_c$ (Theorem~\ref{thm:OU} and
Corollary~\ref{cor:sigma_c}). Third, in the strong-relapse
regime, we use a quasi-steady-state (QSS) reduction to eliminate
the fast quitter variable $R$ and establish an \emph{exact},
if-and-only-if extinction threshold $\beta<D$ for the reduced
model, valid for all $\alpha\ge0$ (Theorem~\ref{thm:QSS_local}, \ref{thm:QSS_global}).
Finally, we derive a closed-form maximum likelihood estimator
for $\alpha$ using individual-level abstinence survival data
from the Population Assessment of Tobacco and Health (PATH)
study, thereby resolving the structural non-identifiability
associated with prevalence-only data
(Section~\ref{sec:PATH}).

\par\noindent\textbf{Organisation.}
Section~\ref{sec:model} defines the model, and
Section~\ref{sec:wp} establishes its well-posedness.
Sections~\ref{sec:policy} and~\ref{sec:OU} analyse the
policy-driven threshold and OU noise, respectively, while
Section~\ref{sec:QSS} proves the sharp threshold in the
strong-relapse regime. Section~\ref{sec:data} describes the PATH
calibration and presents the results, followed by the full
numerical experiments in Section~\ref{sec:num}.
Section~\ref{sec:disc} discusses limitations, and
Section~\ref{sec:concl} concludes. The appendices provide the
full technical proofs.
\section{The model}\label{sec:model}
\subsection{Compartments and deterministic skeleton}
We retain the four-compartment structure of
\cite{zeb2021}: potential smokers $P$, regular smokers
$C$, temporary quitters $R$, and permanent quitters $Q$,
with $P+C+R+Q=1$. The deterministic system is
\begin{equation}\label{eq:det}
\begin{aligned}
\dot P&=\mu(1-P)-\beta PC, &
\dot C&=\beta PC-DC+\alpha CR,\\
\dot R&=\gamma C-(\mu+\rho_2)R-\alpha CR, &
\dot Q&=\rho_1C+\rho_2R-\mu Q,
\end{aligned}
\end{equation}
where $D=\gamma+\mu+\rho_1$ is the total removal rate
from the smoker compartment, $a=\mu+\rho_2$, and
$\Rzero=\beta/D$ is the basic reproduction ratio. The
population simplex is
\[
\Delta=\{(P,C,R,Q)\in\mathbb{R}_{\geq0}^{4}:
P+C+R+Q=1\}.
\]

\begin{figure}[tbp]
\centering
\begin{tikzpicture}[
  box/.style={draw,rounded corners,align=center,
    minimum width=2.45cm,minimum height=9mm},
  flow/.style={-{Stealth[length=2mm]},thick}]
  \node[box] (P) at (0,0) {$P$\\Potential smokers};
  \node[box] (C) at (5,0) {$C$\\Current smokers};
  \node[box] (R) at (5,-2.3) {$R$\\Temporary quitters};
  \node[box] (Q) at (0,-2.3) {$Q$\\Permanent quitters};
  \draw[flow] (P) -- node[above]
    {$\beta_{\mathrm{eff}}\,PC$} (C);
  \draw[flow] (C) to[bend right=28] node[right]
    {$\gamma C$} (R);
  \draw[flow] (R) to[bend right=28] node[left]
    {$\alpha CR$} (C);
  \draw[flow] (C) -- node[above,sloped]
    {$\rho_1 C$} (Q);
  \draw[flow] (R) -- node[below] {$\rho_2 R$} (Q);
\end{tikzpicture}
\par\smallskip\footnotesize Population turnover returns
members of $C$, $R$, and $Q$ to $P$ at rate $\mu$; their
combined contribution is $\mu(1-P)$ in the $P$ equation.
\caption{Compartments and behavioural transitions.}
\label{fig:compartments}
\end{figure}

\subsection{Policy-driven contact rate}
\label{sec:policyrate}
We model policy interventions as successive permanent
reductions in the contact rate. Let $\beta_0$ denote the
initial contact rate and let $0<t_1<\cdots<t_N$ be the
times at which $N$ interventions take effect. Each
intervention has strength $f_i\in(0,1)$, the fraction by
which it reduces the contact rate prevailing immediately
before its introduction. The resulting contact rate is
\begin{equation}\label{eq:beta_t}
\beta(t)=\beta_0\prod_{i=1}^{N}
\bigl(1-f_i\,\mathbf{1}_{\{t\ge t_i\}}\bigr),
\end{equation}
so that $\beta(t)$ is constant between interventions and
decreases multiplicatively at each intervention time:
successive reductions of $20\%$ and $25\%$ leave
$0.8\times0.75=0.6$ of the initial rate.

For an observation period of length $T>0$ we define the
time-averaged contact rate
\[
\bar\beta(T):=\frac{1}{T}\int_0^T\beta(t)\,\dd t
\]
and the corresponding time-averaged reproduction number
$\overline{\Rzero}(T)=\bar\beta(T)/D$.

\subsection{Ornstein--Uhlenbeck coloured noise}
The \emph{effective contact rate} is
\begin{equation}
    \beta_{\mathrm{eff}}(t)=\beta(t)+\eta_t ,
\end{equation}
where $\eta_t$ follows an Ornstein--Uhlenbeck process,
\begin{equation}\label{eq:OU}
    \dd\eta_t = -\kappa\,\eta_t\,\dd t
               + \sigma\sqrt{2}\,\dd W_t ,
\end{equation}
with $\kappa>0$ the mean-reversion rate, $\sigma>0$ the
noise intensity, and $W_t$ a standard Brownian motion.
The factor $\sqrt{2}$ is a conventional scaling that
simplifies the stationary variance. After a short
transient the OU process is stationary, Gaussian, and
mean-zero, with the closed-form moments listed in
Table~\ref{tab:ou-moments}.

\begin{table}[ht!]
    \centering
    \begin{tabular}{@{}ll@{}}
        \toprule
        Property & Formula \\
        \midrule
        Stationary variance &
        $\operatorname{Var}(\eta_t)=\sigma^{2}/\kappa$ \\
        Autocorrelation function &
        $\operatorname{Corr}(\eta_{t},\eta_{t+\tau})
         =e^{-\kappa\tau}$ \\
        Autocorrelation time &
        $\tau_{\text{corr}}=1/\kappa$ \\
        \bottomrule
    \end{tabular}
    \caption{Key moments of the OU process.}
    \label{tab:ou-moments}
\end{table}

The autocorrelation time $1/\kappa$ governs how long an
elevated contact rate persists before returning to its
long-term mean. For social-contact processes, realistic
values of $\kappa$ range from approximately
$0.03$--$1\;\mathrm{yr}^{-1}$, corresponding to
autocorrelation times of 1--30 years
\cite{lyons2007,doebeli2005}.

\subsection{Full stochastic system}
The complete stochastic system is
\begin{equation}\label{eq:S_OU}
\begin{aligned}
\dd P&=\bigl[\mu(1-P)-\beta_{\mathrm{eff}}(t)\,PC\bigr]\dd t,\\
\dd C&=\bigl[\beta_{\mathrm{eff}}(t)\,PC-DC+\alpha CR\bigr]\dd t,\\
\dd R&=\bigl[\gamma C-(\mu+\rho_2)R-\alpha CR\bigr]\dd t,\\
\dd Q&=\bigl[\rho_1C+\rho_2R-\mu Q\bigr]\dd t,\\
\dd\eta_t&=-\kappa\,\eta_t\,\dd t+\sigma\sqrt{2}\,\dd W_t.
\end{aligned}
\end{equation}
The terms are: $\mu(1-P)$, population turnover
replenishing $P$; $-\beta_{\mathrm{eff}}PC$ and
$+\beta_{\mathrm{eff}}PC$, initiation from $P$ to $C$;
$-DC$, cessation and turnover removing smokers;
$+\alpha CR$, relapse from $R$ back to $C$; $\gamma C$,
entry into the temporary-quitter state; and
$\rho_1 C$, $\rho_2 R$, transitions to permanent
cessation. The parameters are summarised in
Table~\ref{tab:params}.

\begin{table}[ht!]
\centering\small
\caption{Parameters of model \eqref{eq:S_OU}.}
\label{tab:params}
\begin{tabular}{lp{0.62\textwidth}}
\toprule
Symbol & Meaning\\
\midrule
$\mu=1/60\;\mathrm{yr}^{-1}$
  & Adult turnover rate\\
$\beta_0=0.141\;\mathrm{yr}^{-1}$
  & Baseline contact rate (NHIS-calibrated)\\
$f_i,\,t_i$
  & Intervention strength and time\\
$\gamma=0.56\;\mathrm{yr}^{-1}$
  & Quit-attempt rate (HP2030 TU-11)\\
$\rho_1=0\;\mathrm{yr}^{-1}$
  & Direct permanent cessation\\
$\rho_2=0.674\;\mathrm{yr}^{-1}$
  & Cessation rate from $R$ (NHIS-calibrated)\\
$\alpha=14.7\;\mathrm{yr}^{-1}$
  & Relapse coefficient (PATH-calibrated,
   Section~\ref{sec:data})\\
$\kappa=0.1\;\mathrm{yr}^{-1}$
  & OU mean-reversion rate
   (10-yr autocorrelation time)\\
$\sigma=0.02\;\mathrm{yr}^{-1/2}$
  & OU noise intensity\\
\bottomrule
\end{tabular}
\end{table}
\section{Well-posedness and simplex invariance}
\label{sec:wp}
\begin{proposition}[Population conservation and
nonnegativity]\label{prop:wellposed}
For any initial state in $\Delta$, system
\eqref{eq:S_OU} has a unique global solution and
remains in $\Delta$ almost surely.
\end{proposition}
\begin{proof}
The OU process has continuous, nonexplosive paths.
Conditional on any such path, the population equations
have locally Lipschitz coefficients. Summing the four
population equations gives
\[
\frac{\dd}{\dd t}(P+C+R+Q)
=\mu\bigl[1-(P+C+R+Q)\bigr],
\]
so an initial total of one is preserved. At each
boundary of the nonnegative orthant the vector field
points inward or is tangent: at $P=0$ the $P$-derivative
is $\mu>0$; at $C=0$ the $C$-derivative is zero; at
$R=0$ the $R$-derivative is $\gamma C\geq0$; at $Q=0$
the $Q$-derivative is $\rho_1C+\rho_2R\geq0$. Bounded
population coordinates and nonexplosion of $\eta_t$
preclude finite-time blow-up.
\end{proof}

\begin{theorem}[Global well-posedness]\label{thm:wp}
For any $\kappa>0$, $\sigma>0$, any
piecewise-constant $\beta(t)$ bounded by $\beta_0$, and
any initial condition
$(P_0,C_0,R_0,Q_0,\eta_0)\in\Delta\times\R$, system
\eqref{eq:S_OU} has a unique global
c\`adl\`ag solution with
$\Pb\{(P,C,R,Q)(t)\in\Delta\;\forall\,t\ge0\}=1$.
If $C_0>0$, then $C(t)>0$ a.s.\ for all $t\ge0$.
\end{theorem}
\begin{proof}
\textbf{Mass.} Adding the first four equations: the
$\beta_{\mathrm{eff}}PC$ terms cancel and all other
terms cancel except $\mu$ and $-\mu T$, where
$T=P+C+R+Q$, so $\dd(T-1)=-\mu(T-1)\dd t$ and
$T\equiv1$.

\textbf{Positivity.} The $C$-equation can be written as
$\dd C=C[\beta_{\mathrm{eff}}(t)P-D+\alpha R]\dd t$,
so
\[
C(t)=C(0)\exp\!\Bigl\{\int_0^t
  [\beta_{\mathrm{eff}}(s)P(s)-D+\alpha R(s)]\dd s\Bigr\}>0
\]
if $C(0)>0$. The $P$-equation is linear with a positive
inhomogeneous term, and $R$, $Q$ are linear in their own
variables with non-negative coupling coefficients.

\textbf{Non-explosion.} On $\Delta$,
$|P|,|C|,|R|\le1$. The OU process has Gaussian moments of
all orders and continuous paths, so it does not explode.
On $\Delta$ the population vector field is bounded
conditional on any OU path, so the standard non-explosion
criterion \cite[Thm.~5.2.1]{mao2007} applies. Jumps in
$\beta(t)$ are finite and bounded.
\end{proof}
\section{Local threshold at the smoking-free
equilibrium}\label{sec:local}
The smoking-free equilibrium is $E_0=(1,0,0,0)$. For a
constant baseline $\beta$, the basic reproduction ratio
is
\[
\Rzero=\frac{\beta}{D}.
\]
It governs local invasion at $E_0$; it does not by
itself determine the global fate of every initial
condition when relapse is present
(Section~\ref{sec:relapse}).

\begin{theorem}[Pathwise linearised invasion
exponent]\label{thm:exponent}
Assume the time average
\[
\bar\beta=\lim_{t\to\infty}\frac{1}{t}\int_0^t
\beta(s)\,\dd s
\]
exists and is finite. The linearised smoker equation at
$E_0$ is
\[
\dot C_{\mathrm{lin}}
=(\beta(t)+\eta_t-D)\,C_{\mathrm{lin}}.
\]
For stationary OU noise in \eqref{eq:OU},
\[
\lim_{t\to\infty}\frac{1}{t}
\log\frac{C_{\mathrm{lin}}(t)}{C_{\mathrm{lin}}(0)}
=\bar\beta-D
\quad\text{a.s.}
\]
Consequently, the linearised smoking-free state
contracts exponentially when $\bar\beta<D$ and expands
when $\bar\beta>D$. The equality case is not classified
by this exponent.
\end{theorem}
\begin{proof}
The linearised equation has the explicit solution
\[
\log\frac{C_{\mathrm{lin}}(t)}{C_{\mathrm{lin}}(0)}
=\int_0^t[\beta(s)-D]\,\dd s+\int_0^t\eta_s\,\dd s.
\]
The stationary OU process is ergodic with mean zero, so
its time average converges almost surely to zero
\cite{daprato1996}. The deterministic time average
converges to $\bar\beta$. Dividing by $t$ gives the
result.
\end{proof}

\begin{remark}[Scope of the threshold]
Theorem~\ref{thm:exponent} is a local, linearised
result. Relapse contributes the nonlinear term
$\alpha CR$, which vanishes in the linearisation at
$E_0$ but can change the global equilibrium structure.
Thus $\Rzero<1$ establishes local stability of $E_0$;
it does not by itself prove global extinction for every
initial condition and every $\alpha$.
Table~\ref{tab:threshold-summary} distinguishes the
conclusions supported by each calculation from those
that require additional analysis.
\end{remark}

\begin{table}[ht!]
\centering\small
\caption{Scope of the principal threshold and
equilibrium results.}
\label{tab:threshold-summary}
\resizebox{\linewidth}{!}{%
\begin{tabular}{p{2.5cm}p{6.0cm}p{5.7cm}}
\toprule
Quantity or result &
  What follows from the stated equations &
  What does not follow from it alone\\
\midrule
$\lambda=\bar\beta-D$ &
  Localised pathwise growth or decay of the
  linearised smoker class under centred stationary
  OU noise &
  Global extinction or persistence for all initial
  states when relapse is present\\
Finite-horizon variance $V_T$ &
  Gaussian uncertainty in the linearised log
  prevalence over a specified horizon &
  A variance-induced change in the asymptotic
  linearised exponent\\
Finite permanent policy schedule &
  Timing changes cumulative exposure over a
  finite horizon; the eventual exponent uses the
  final baseline rate &
  A timing effect on the eventual exponent when
  the final rate is unchanged\\
Positive roots of $g(C)=0$ &
  Positive equilibria can coexist with a
  locally stable smoking-free equilibrium &
  Stability of each positive equilibrium or the
  global basin structure\\
\bottomrule
\end{tabular}%
}
\end{table}
\section{Policy timing and finite-horizon
behaviour}\label{sec:policy}
Consider a finite set of permanent interventions at
times $0<t_1<\cdots<t_N$. If intervention $i$ reduces
the current rate by a fraction $f_i\in(0,1)$, set
\[
\beta(t)=\beta_0\prod_{i=1}^{N}
\left(1-f_i\,\mathbf{1}_{\{t\geq t_i\}}\right).
\]
For a finite horizon $T$, define
\[
\bar\beta_T=\frac{1}{T}\int_0^T\beta(s)\,\dd s.
\]
If $t_0=0<t_1<\cdots<t_N<t_{N+1}=T$ and $\beta_j$ is
the rate on $[t_j,t_{j+1})$, then
\[
\bar\beta_T=\frac{1}{T}
\sum_{j=0}^{N}\beta_j(t_{j+1}-t_j).
\]
The placement of an intervention can therefore change
finite-horizon exposure: a single 30\% reduction applied
at time zero gives $\bar\beta_T=0.70\,\beta_0$, while
the same reduction at $T/2$ gives
$\bar\beta_T=0.85\,\beta_0$.

If only finitely many permanent interventions occur,
$\beta(t)$ eventually equals a constant $\beta_\infty$,
and the asymptotic exponent in
Theorem~\ref{thm:exponent} is $\beta_\infty-D$
regardless of when those interventions occurred. Timing
changes the transient and finite-horizon outcome, not
this eventual exponent.

\begin{proposition}[Finite-horizon distribution near
$E_0$]\label{prop:finite}
Suppose $\eta_t$ is stationary and the linearised
equation in Theorem~\ref{thm:exponent} applies over
$[0,T]$. Then
\[
\log\frac{C_{\mathrm{lin}}(T)}{C_{\mathrm{lin}}(0)}
\sim \mathcal{N}\!\left(T(\bar\beta_T-D),\;V_T\right),
\]
where
\begin{equation}\label{eq:varH}
V_T=\operatorname{Var}\!\left(\int_0^T\eta_s\,\dd s\right)
=\frac{2\sigma^2T}{\kappa^2}
-\frac{2\sigma^2}{\kappa^3}
  \bigl(1-e^{-\kappa T}\bigr).
\end{equation}
In particular, within this linearised approximation,
\[
\Prob\{C_{\mathrm{lin}}(T)<C_{\mathrm{lin}}(0)\}
=\Phi_{\mathrm{N}}\!\left(
\frac{(D-\bar\beta_T)\,T}{\sqrt{V_T}}\right),
\]
where $\Phi_{\mathrm{N}}$ is the standard normal
distribution function.
\end{proposition}
\begin{proof}
The integrated OU process is Gaussian with covariance
$\operatorname{Cov}(\eta_s,\eta_u)
=(\sigma^2/\kappa)e^{-\kappa|s-u|}$, so
\[
\operatorname{Var}\!\left(\int_0^T\eta_s\,\dd s\right)
=2\frac{\sigma^2}{\kappa}
\int_0^T(T-u)\,e^{-\kappa u}\,\dd u,
\]
which evaluates to \eqref{eq:varH}. The distribution
statement follows from the explicit solution in
Theorem~\ref{thm:exponent}.
\end{proof}

\begin{figure}[ht!]
\centering
\begin{tikzpicture}[x=0.65cm,y=1.35cm]
  \draw[->] (0,-0.6) -- (0,1.68)
    node[above,align=center]
      {Log relative\\prevalence};
  \draw[->] (0,0) -- (10.65,0) node[right] {Time};
  \draw[gray] (5,-0.04)--(5,0.04) node[above] {$5$};
  \draw[gray] (10,-0.04)--(10,0.04)
    node[below right] {$10$};
  \draw[black,thick] (0,0)--(10,1.5);
  \draw[blue,thick] (0,0)--(10,-0.5);
  \draw[red,dashed,thick] (0,0)--(5,0.75)--(10,0.5);
  \node[black,above left] at (10,1.5) {No policy};
  \node[blue,below right] at (9.5,-0.47) {At $t=0$};
  \node[red,above right] at (9.5,0.52) {At $t=5$};
  \node[left] at (0,1.5) {$1.5$};
  \node[left] at (0,-0.5) {$-0.5$};
\end{tikzpicture}
\caption{Linearised log-prevalence under the policy
scenarios in Table~\ref{tab:policy-example}. The
delayed reduction allows initial growth before the rate
falls; both intervention scenarios share the same
post-intervention exponent.}
\label{fig:policy-example}
\end{figure}
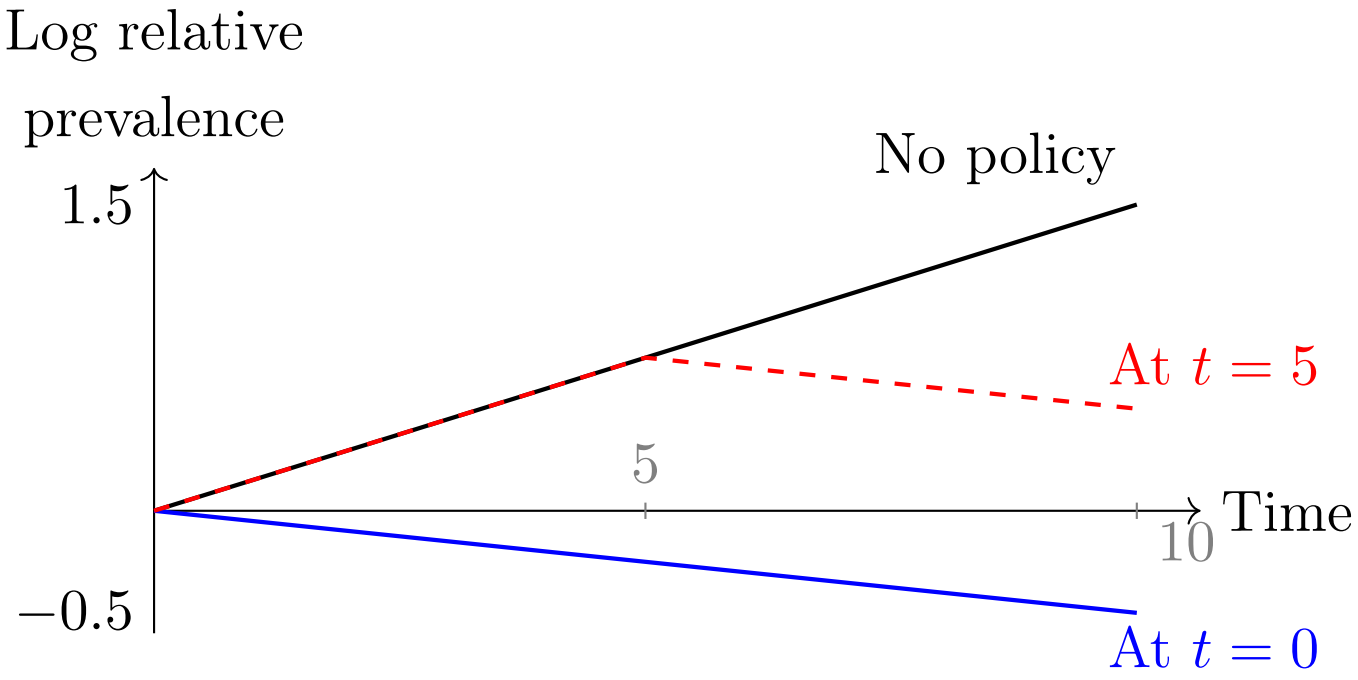

For a fully specified illustration, take
$\beta_0=0.8$, $D=0.65$, a permanent 25\% reduction,
and $T=10$. Table~\ref{tab:policy-example} and
Fig.~\ref{fig:policy-example} show the linearised
log-prevalence trajectories.

\begin{table}[ht!]
\centering\small
\caption{Illustrative finite-horizon policy comparison
for $\beta_0=0.8$, $D=0.65$, $f=0.25$, $T=10$.}
\label{tab:policy-example}
\resizebox{\linewidth}{!}{%
\begin{tabular}{lrrrr}
\toprule
Scenario & $\bar\beta_T$ & $\beta(T)$ &
  $\log[C_{\rm lin}(T)/C_{\rm lin}(0)]$ &
  Eventual exponent\\
\midrule
No intervention
  & 0.800 & 0.800 & $+1.500$ & $+0.150$\\
Reduction at $t=0$
  & 0.600 & 0.600 & $-0.500$ & $-0.050$\\
Reduction at $t=5$
  & 0.700 & 0.600 & $+0.500$ & $-0.050$\\
\bottomrule
\end{tabular}%
}
\end{table}

\begin{theorem}[Deterministic policy threshold]
\label{thm:policy}
Let $\alpha=0$ and $\eta_t\equiv0$, and suppose the
limit
\begin{equation}\label{eq:policy_thrs}
\overline{\mathcal{R}}_\infty:=\lim_{t\to\infty}\frac{1}{t}
\int_0^t\frac{\beta(s)}{D}\,\dd s
\end{equation}
exists. If $\overline{\mathcal{R}}_\infty<1$, then $E_0$
is globally attracting on the interior of $\Delta$ and
$\ln C(t)/t\to D(\overline{\mathcal{R}}_\infty-1)$ as
$t\to\infty$. If $\overline{\mathcal{R}}_\infty>1$, then
$E_0$ is not globally attracting: smokers persist for
initial conditions with $C(0)>0$.
\end{theorem}
\begin{proof}
\textbf{Sufficiency.} With $\alpha=0$, the $C$-equation
is $\dot C=C[\beta(t)P-D]$. Since $0<P\le1$,
$\dot C/C\le\beta(t)-D$, so
\[
\ln\frac{C(t)}{C(0)}
\le\int_0^t[\beta(s)-D]\dd s
=Dt\,(\overline{\mathcal{R}}_\infty-1+o(1)).
\]
If $\overline{\mathcal{R}}_\infty<1$, the right-hand
side tends to $-\infty$ and $C(t)\to0$. Then
$P(t)\to1$, so $\dot C/C=\beta(t)P-D$ has the same
time average as $\beta(t)-D$, which gives the stated
limit.

\textbf{Non-attraction.} If $\overline{\mathcal{R}}_\infty>1$
and $C$ were to tend to zero, then $P(t)\to1$ (from the
$P$-equation), and $\dot C/C=\beta(t)P-D$ would have
time average $D(\overline{\mathcal{R}}_\infty-1)>0$,
forcing $\ln C(t)\to+\infty$, a contradiction. Hence
$C$ does not tend to zero.
\end{proof}

\begin{remark}[Timing matters for finite horizons]
\label{rem:timing}
For a finite observation window $[0,T]$, the
time-averaged contact rate depends on the \emph{integral}
of $\beta(t)$, not just its final value. A single
intervention $f=0.5$ at $t=0$ gives
$\bar\beta(T)=0.5\,\beta_0$ for all $T$. Two interventions
$f=0.3$ each at $t=0$ and $t=T/2$ give, under
\eqref{eq:beta_t}, the rate $0.7\beta_0$ on $[0,T/2)$ and
$0.49\beta_0$ on $[T/2,T]$, hence
$\bar\beta(T)=\beta_0(0.7+0.49)/2=0.595\,\beta_0$, which
is larger than $0.5\,\beta_0$; the single early
intervention is more effective over this horizon. (The
comparison also differs in total reduction, $0.5$ versus
$0.51$; the pure timing effect is shown by the
single-intervention example above.)
\end{remark}
\section{Ornstein--Uhlenbeck noise: finite-time
effects}\label{sec:OU}
We analyse the effect of OU noise on the smoker dynamics
in the absence of relapse ($\alpha=0$) and with a
constant baseline rate $\beta(t)\equiv\beta$. Near $E_0$
(where $P\approx1$) the system reduces to the
two-dimensional SDE
\begin{equation}\label{eq:OU_sys}
\dd C=C(\beta+\eta_t-D)\dd t,
\qquad
\dd\eta_t=-\kappa\,\eta_t\,\dd t
+\sigma\sqrt{2}\,\dd W_t.
\end{equation}

\begin{theorem}[OU asymptotic exponent]
\label{thm:OU}
Consider system \eqref{eq:OU_sys} with stationary OU
noise. Then
\[
\lim_{t\to\infty}\frac{\ln C(t)}{t}
=\beta-D
\quad\text{a.s.}
\]
The almost-sure asymptotic extinction exponent is
therefore \emph{identical} to the deterministic case.
The OU noise, being mean-zero with
$\int_0^t\eta_s\dd s=o(t)$ a.s., does not modify the
exponent.
\end{theorem}
\begin{proof}
See Appendix~\ref{app:OU_proof}. The key step is that
the $C$-equation has no $\dd W$ term (noise enters
through the coefficient, not the diffusion), so
the chain rule gives
$\dd\ln C=(\beta+\eta_t-D)\dd t$ with no second-order
correction.
\end{proof}

\begin{remark}[Comparison with white noise]
\label{rem:OU_white}
The result in Theorem~\ref{thm:OU} is qualitatively
different from the standard white-noise model
$\dd C=C(\beta-D)\dd t+\sigma_C C\dd W$, for which
It\^o's formula gives
$\dd\ln C=(\beta-D-\sigma_C^2/2)\dd t+\sigma_C\dd W$
and the exponent is shifted by the It\^o correction
$-\sigma_C^2/2$. In the OU model \eqref{eq:OU_sys}, the
noise enters the \emph{coefficient}
$\beta_{\mathrm{eff}}$, not the diffusion, so no It\^o
correction arises. The OU noise affects the
\emph{finite-time} distribution of the log-prevalence,
not the asymptotic exponent.
\end{remark}

The finite-time effect is captured by the variance of
the integrated noise. From Proposition~\ref{prop:finite},
\[
\ln\frac{C(T)}{C(0)}
\sim\mathcal{N}\!\bigl(T(\beta-D),\;V_T\bigr),
\]
with $V_T$ given by \eqref{eq:varH}. The variance
$V_T$ depends on the autocorrelation time $1/\kappa$:
for $\kappa T\gg1$, $V_T\approx2\sigma^2T/\kappa^2$,
while for $\kappa T\ll1$,
$V_T\approx\sigma^2T^2/\kappa$ (the integral of a nearly
constant process with variance $\sigma^2/\kappa$).

\begin{corollary}[Critical noise intensity for
finite-horizon extinction]\label{cor:sigma_c}
Fix a horizon $T$ and a target probability
$p\in(\tfrac12,1)$. Define $\sigma_c(\kappa)$ as the largest
$\sigma$ for which
$\Prob\{C(T)<C(0)\}\ge p$ holds at the linearised
level. Then
\[
\sigma_c(\kappa)
=\frac{(D-\beta)\,T}{z_p\sqrt{V_T/\sigma^2}},
\]
where $z_p$ is the standard normal quantile. For
$\kappa T\gg1$, $\sqrt{V_T/\sigma^2}\approx\sqrt{2T}/\kappa$,
so $\sigma_c\propto\kappa$: fast noise
(large $\kappa$) averages out over the horizon and
therefore tolerates \emph{greater} intensity for the same
finite-time extinction probability. This
$\kappa$-dependence is absent from the white-noise
model, where the It\^o correction $-\sigma_C^2/2$ is
independent of any correlation parameter.
\end{corollary}

\begin{remark}[Practical implication]
For realistic social-contact autocorrelation
($\kappa\approx0.03$--$1\;\mathrm{yr}^{-1}$) and
$D\approx0.58\;\mathrm{yr}^{-1}$, the autocorrelation
time $1/\kappa$ is of the same order as the dynamical
time $1/D$. In this \emph{intermediate-OU} regime,
$V_T$ interpolates between the slow-noise and
fast-noise limits, and the finite-time extinction
probability is sensitive to $\kappa$. This is a
new feature of the model: the policy-relevant
quantity (probability of meeting a time-bound target)
depends on the \emph{memory} of the noise, not just its
variance.
\end{remark}
\section{Relapse and the endemic-equilibrium
equation}\label{sec:relapse}
For a constant deterministic rate $\beta$ and
$\eta_t=0$, linearisation at $E_0$ gives the eigenvalue
$\beta-D$ in the current-smoker direction. This local
threshold is independent of $\alpha$ because relapse is
a second-order term near $C=R=0$. Positive equilibria,
however, depend on $\alpha$.

At any equilibrium with $C>0$, the $P$- and
$R$-equations give
\[
P^*(C)=\frac{\mu}{\mu+\beta C},
\qquad
R^*(C)=\frac{\gamma C}{a+\alpha C}.
\]
The $C$-equation then requires
\begin{equation}\label{eq:g}
g(C):=
\frac{\beta\mu}{\mu+\beta C}-D
+\frac{\alpha\gamma C}{a+\alpha C}=0,
\qquad 0<C<1.
\end{equation}
For any root in $(0,1)$,
$Q^*=(\rho_1C+\rho_2R^*)/\mu$ completes the
equilibrium, and the mass constraint
$P^*+C+R^*+Q^*=1$ is automatically satisfied.

At the local threshold $\beta=D$, $g(0)=0$ and
\[
g'(0)=-\frac{D^2}{\mu}+\frac{\alpha\gamma}{a}.
\]
The critical relapse coefficient at which the local
shape of $g$ changes at $\beta=D$ is
\begin{equation}\label{eq:alpha-critical}
\alpha_c=\frac{aD^2}{\mu\gamma}.
\end{equation}
For $\alpha>\alpha_c$, $g(C)$ initially increases from
zero at $C=0$ when $\beta=D$, the local mechanism
associated with a backward bifurcation
\cite{brauer2004,hadeler1997}. This value applies at
$\beta=D$; it is not the fold value for an arbitrary
subcritical $\beta$.

For the baseline parameters in Table~\ref{tab:params},
the saddle-node fold at
$\beta_0=0.141\;\mathrm{yr}^{-1}$ is obtained by
solving $g(C)=0$ and $\partial_Cg(C)=0$ simultaneously,
where
\[
\partial_Cg(C)=-\frac{\beta^2\mu}{(\mu+\beta C)^2}
+\frac{\alpha\gamma a}{(a+\alpha C)^2}.
\]
The numerical solution is
$\alpha_{\mathrm{fold}}\approx50.69\;\mathrm{yr}^{-1}$
and $C_{\mathrm{fold}}\approx0.2052$. This fold differs
from $\alpha_c$ in \eqref{eq:alpha-critical} because
the baseline rate is below $D$.
Table~\ref{tab:baseline} records the baseline inputs and
derived quantities.

\begin{table}[ht!]
\centering\small
\caption{Baseline parameter inputs and derived
quantities.}
\label{tab:baseline}
\resizebox{\linewidth}{!}{%
\begin{tabular}{p{3.2cm}p{4.0cm}p{6.5cm}}
\toprule
Quantity & Value & Interpretation\\
\midrule
$\mu$ & $1/60=0.01667\;\mathrm{yr}^{-1}$
  & Turnover rate\\
$\gamma$ & $0.56\;\mathrm{yr}^{-1}$
  & Quit-attempt rate\\
$\rho_1,\rho_2$ & $0,\;0.674\;\mathrm{yr}^{-1}$
  & Cessation rates\\
$\beta_0$ & $0.141\;\mathrm{yr}^{-1}$
  & Baseline contact rate\\
$D=\gamma+\mu+\rho_1$
  & $0.57667\;\mathrm{yr}^{-1}$
  & Smoker removal rate\\
$\Rzero=\beta_0/D$ & $0.2445$
  & Local reproduction ratio\\
$\beta_0-D$ & $-0.43567\;\mathrm{yr}^{-1}$
  & Linearised exponent\\
$\alpha$ (PATH-calibrated)
  & $14.7\;\mathrm{yr}^{-1}$
  & Relapse coefficient\\
$\alpha_c$ at $\beta=D$
  & $24.61\;\mathrm{yr}^{-1}$
  & Value from Eq.~\eqref{eq:alpha-critical}\\
$\alpha_{\mathrm{fold}}$ at $\beta_0$
  & $50.69\;\mathrm{yr}^{-1}$
  & Equilibrium-fold value\\
\bottomrule
\end{tabular}%
}
\end{table}

\begin{proposition}[The reproduction threshold is
local]\label{prop:localglobal}
For constant $\beta$, $E_0$ is locally asymptotically
stable if $\beta<D$ and unstable if $\beta>D$. The
condition $\beta<D$ alone does not imply global
extinction for all relapse strengths: depending on
parameters, \eqref{eq:g} can have positive roots while
$E_0$ remains locally stable.
\end{proposition}
\begin{proof}
The eigenvalue in the $C$ direction at $E_0$ is
$\beta-D$; the remaining population directions have
negative eigenvalues $-\mu$, $-a$, and $-\mu$. The
nonlinear relapse term does not enter this Jacobian.
The second statement follows from the counterexample
below.
\end{proof}

\begin{figure}[ht!]
\centering
\begin{tikzpicture}[x=6.2cm,y=4.8cm]
  \draw[->] (0,0)--(0,0.63)
    node[above] {$g(C)$ (shifted by $+0.5$)};

  \draw[->] (0,0)--(1.04,0) node[right] {$C$};
  \draw[gray,dashed] (0,0.5)--(1,0.5)
    node[right] {$g(C)=0$};
  \draw[gray] (0.5,0.49)--(0.5,0.51)
    node[below] {$0.5$};
  \draw[gray] (1,0.49)--(1,0.51)
    node[below] {$1$};
  \draw[black,thick] plot coordinates {
    (0,0.06433) (0.0025,0.50000) (0.01,0.57716)
    (0.02,0.58524) (0.05,0.57479) (0.10,0.55587)
    (0.20,0.53378) (0.30,0.52190) (0.40,0.51453)
    (0.50,0.50952) (0.60,0.50590) (0.70,0.50315)
    (0.80,0.50100) (0.8554,0.50000) (0.90,0.49927)
    (1,0.49785)};
  \fill (0.0025,0.5) circle (1.1pt);
  \fill (0.8554,0.5) circle (1.1pt);
  \node[above] at (0.12,0.615)
    {$C_1^*\approx0.0025$};
  \draw[->] (0.12,0.605)--(0.008,0.515);
  \node[above right] at (0.8554,0.5)
    {$C_2^*\approx0.8554$};
  \node[left] at (0,0.5) {$0$};
\end{tikzpicture}
\caption{The equilibrium function $g(C)$ for the
counterexample parameter set. The vertical coordinate
is shifted by $+0.5$ to display negative and positive
values. Roots are listed in Table~\ref{tab:roots}.}
\label{fig:roots}
\end{figure}
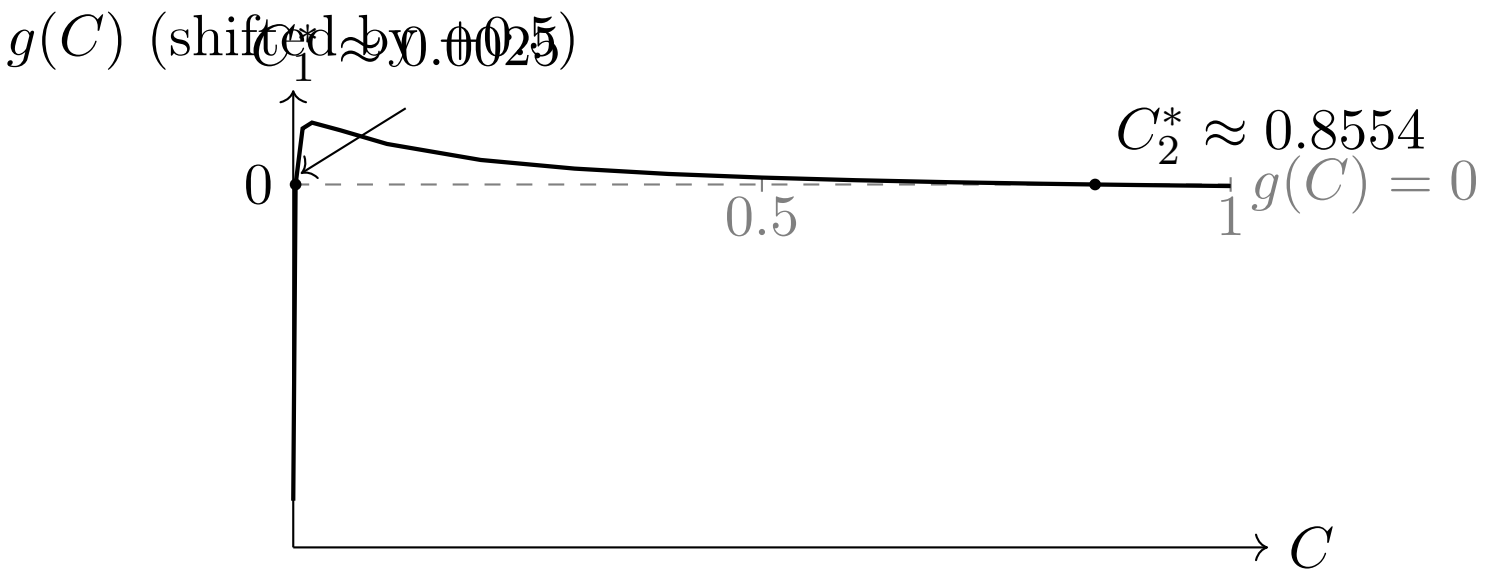

\begin{remark}[Counterexample for large $\alpha$]
Take $\mu=1/60$, $\gamma=0.56$, $\rho_1=0$,
$\rho_2=0.674$, $\beta=0.141$, and $\alpha=1000$, in
reciprocal-year units. Then $D=0.57667>\beta$ and
$a=0.69067$, but \eqref{eq:g} satisfies
\[
g(0)=-0.43567<0,\quad
g(0.05)=0.07479>0,\quad
g(1)=-0.00215<0.
\]
Continuity gives at least two positive roots in
$(0,1)$. Each root defines a positive equilibrium in
$\Delta$. Thus the disease-free equilibrium can be
locally stable while positive equilibria also exist.
These values are a mathematical counterexample, not a
data-based estimate. The two roots and their
corresponding equilibrium states are reported in
Table~\ref{tab:roots}; Fig.~\ref{fig:roots} plots the
sign changes of $g(C)$.
\end{remark}

The equilibrium calculation does not classify the
stability of every positive equilibrium. A global
extinction theorem would need additional hypotheses
that rule out positive attractors, or a separate global
Lyapunov argument for the full system
(Section~\ref{sec:QSS}).

\begin{table}[ht!]
\centering\small
\caption{Positive equilibria for the counterexample.
Rates are as specified in the remark.}
\label{tab:roots}
\begin{tabular}{rrrrrr}
\toprule
Root & $P^*$ & $C^*$ & $R^*$ & $Q^*$
  & $|g(C^*)|$\\
\midrule
Lower & 0.979330 & 0.002495 & 0.000439
  & 0.017736 & $<10^{-6}$\\
Upper & 0.121407 & 0.855405 & 0.000560
  & 0.022628 & $<10^{-6}$\\
\bottomrule
\end{tabular}
\end{table}

\subsection{Deterministic baseline
simulations}\label{sec:baseline-sim}
To illustrate the full four-compartment dynamics, we
integrate system \eqref{eq:det} from
$(P,C,R,Q)=(0.645,0.209,0.010,0.136)$ over a 200-year
horizon for several values of $\alpha$ at
$\beta=0.141\;\mathrm{yr}^{-1}$.
Table~\ref{tab:baseline-grid} reports selected values.
The equilibrium roots are computed independently from
\eqref{eq:g}. At $\alpha=50$, the trajectory remains at
$C=0.275$ at the last saved time even though $g(C)$ has
no positive root; this is a long transient, not evidence
of an endemic equilibrium. At $\alpha=100$, two
positive roots exist, and the simulated endpoint is
close to the upper root.

\begin{table}[ht!]
\centering\small
\caption{Selected deterministic full-model outputs at
$\beta=0.141\;\mathrm{yr}^{-1}$. Simulation values are
at $t=199.9$~yr; equilibrium roots solve
Eq.~\eqref{eq:g}.}
\label{tab:baseline-grid}
\resizebox{\linewidth}{!}{%
\begin{tabular}{rlll}
\toprule
$\alpha$ ($\mathrm{yr}^{-1}$) &
  $C_{\rm full}(199.9)$ &
  Positive roots of $g(C)=0$ & Interpretation\\
\midrule
20 & $7.02\times10^{-36}$ & None
  & Near-zero endpoint\\
50 & $0.275$ & None
  & Long transient; no positive root\\
100 & $0.612$ & $0.0351,\;0.6077$
  & Endpoint near the upper root\\
\bottomrule
\end{tabular}%
}
\end{table}

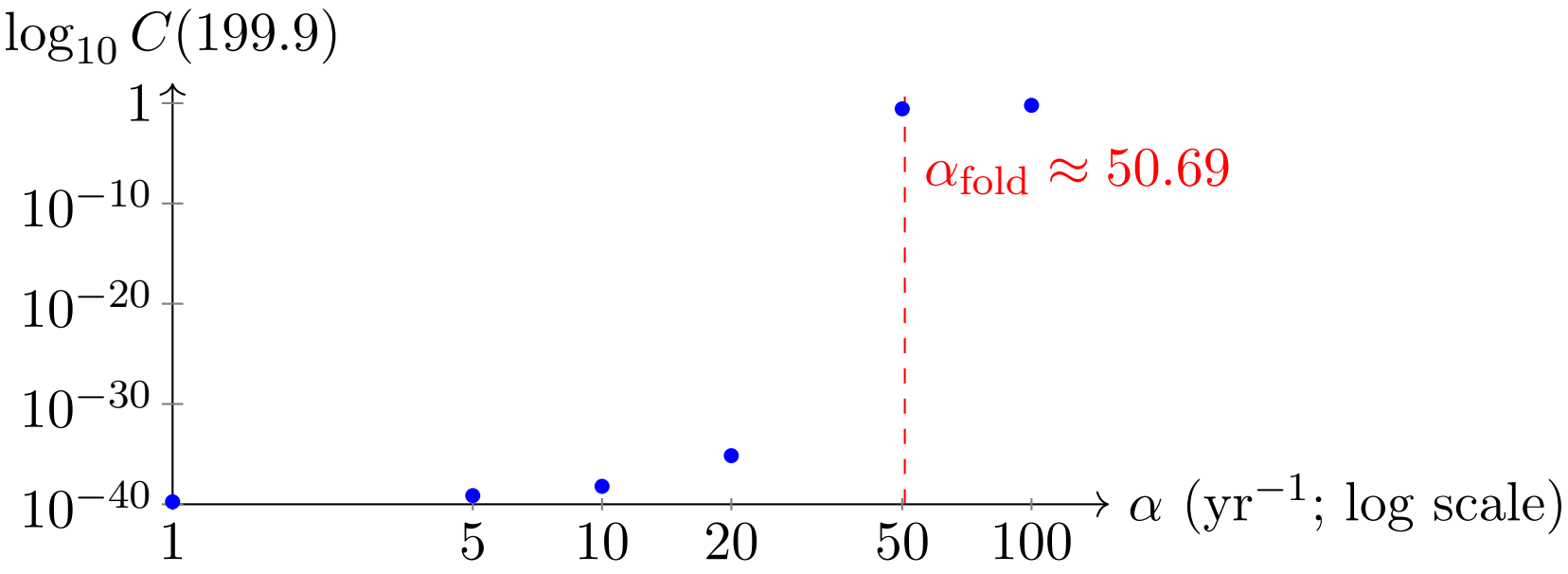
\begin{figure}[ht!]
\centering
\begin{tikzpicture}[x=3.0cm,y=0.07cm]
  \draw[->] (0,0)--(0,42)
    node[above,align=center]
      {$\log_{10}C(199.9)$};
  \draw[->] (0,0)--(2.18,0)
    node[right]
      {$\alpha$ ($\mathrm{yr}^{-1}$; log scale)};
  \foreach \y/\lab in {0/{10^{-40}},10/{10^{-30}},
    20/{10^{-20}},30/{10^{-10}},40/{1}} {
    \draw[gray] (-0.025,\y)--(0.025,\y);
    \node[left] at (0,\y) {$\lab$};
  }
  \foreach \x/\lab in {0/1,0.699/5,1/10,1.301/20,
    1.699/50,2/100} {
    \draw[gray] (\x,-0.6)--(\x,0.6);
    \node[below] at (\x,0) {$\lab$};
  }
  \draw[red,dashed] (1.705,0)--(1.705,41);
  \fill[blue] (0,0.248) circle (1.5pt);
  \fill[blue] (0.699,0.862) circle (1.5pt);
  \fill[blue] (1,1.790) circle (1.5pt);
  \fill[blue] (1.301,4.846) circle (1.5pt);
  \fill[blue] (1.699,39.439) circle (1.5pt);
  \fill[blue] (2,39.787) circle (1.5pt);
  \node[red,above right] at (1.705,29)
    {$\alpha_{\mathrm{fold}}\approx50.69$};
\end{tikzpicture}
\caption{Full-model endpoint values for six tested
relapse coefficients at $\beta=0.141$. The dashed line
marks the independently computed equilibrium fold. The
points are finite-time solver outputs, not a fitted
response curve.}
\label{fig:baseline-grid}
\end{figure}
\section{Sharp threshold in the strong-relapse
regime}\label{sec:QSS}
\subsection{The open problem}
The extinction theorem of \cite{zebsk2021} requires
$\alpha\gamma/(\mu+\rho_2)<D$. For the calibrated
parameters ($\alpha=14.7$, $\gamma=0.56$,
$\mu+\rho_2=0.691$):
\[
\frac{\alpha\gamma}{\mu+\rho_2}
=\frac{14.7\times0.56}{0.691}\approx11.9
\;\gg\; D=0.577.
\]
No existing threshold applies in this regime.

\subsection{Quasi-steady-state reduction}
The relaxation time of $R$ is
$\tau_R=1/(\mu+\rho_2+\alpha C)$. For $\alpha=14.7$
and $C\approx0.09$: $\tau_R\approx0.50$~yr, while
$\tau_C=1/D\approx1.73$~yr. The ratio is
$\varepsilon:=\tau_R/\tau_C\approx0.29$. The QSS
manifold is
\begin{equation}\label{eq:QSS_manifold}
\mathcal{M}_{\QSS}
=\bigl\{(P,C,R,Q):
R=R^*(C):=\frac{\gamma C}{\mu+\rho_2+\alpha C}
\bigr\}.
\end{equation}
On $\mathcal{M}_{\QSS}$, for small $C$ (with
$P\approx1$, $Q\approx0$), the reduced $C$-dynamics
are
\begin{equation}\label{eq:reduced_smallC}
\dot C=C\Bigl[
\beta-D+\frac{\alpha\gamma C}{\mu+\rho_2+\alpha C}
\Bigr].
\end{equation}
The relapse term $\alpha\gamma C/(\mu+\rho_2+\alpha C)$
is $O(C)$ near $C=0$, so the linearised growth rate at
$C=0$ is $\beta-D$, independent of $\alpha$.

\subsection{Sharp local threshold}
\begin{theorem}[Local threshold, all
$\alpha$]\label{thm:QSS_local}
For the deterministic system \eqref{eq:det} with
constant $\beta$ and any $\alpha\ge0$, the smoking-free
equilibrium $E_0$ is locally asymptotically stable if
and only if $\beta<D$ (for $\beta>D$ it is unstable).
\end{theorem}
\begin{proof}
The Jacobian at $E_0=(1,0,0,0)$ has eigenvalues
$\beta-D$, $-\mu$, $-(\mu+\rho_2)$, and $-\mu$. The
relapse term $\alpha CR$ is quadratic in $(C,R)$ and
does not enter the Jacobian. Local stability is
therefore determined by $\beta-D<0$.
\end{proof}

\subsection{Sharp equilibrium threshold and global
attraction}
The local result does not extend to all $\alpha$: for
$\alpha>\alpha_{\mathrm{fold}}(\beta)$, positive
equilibria coexist with the stable $E_0$
(Proposition~\ref{prop:localglobal}). The correct
statement combines the local condition with the
absence of positive equilibria.

\begin{theorem}[Sharp equilibrium threshold]
\label{thm:QSS_global}
Consider the deterministic system \eqref{eq:det} with
constant $\beta$ and $\alpha\ge0$. The following are
equivalent:
\begin{enumerate}[label=(\alph*)]
\item $E_0$ is locally asymptotically stable and is the
  only equilibrium in the interior of $\Delta$ together
  with the boundary $C=0$; i.e.\ there is no equilibrium
  with $C>0$;
\item (i) $\beta<D$, and (ii) $g(C)<0$ for all
  $C\in(0,1)$, where $g$ is defined in \eqref{eq:g}.
\end{enumerate}
Condition (ii) is satisfied when
$\alpha<\alpha_{\mathrm{fold}}(\beta)$, where
$\alpha_{\mathrm{fold}}$ is the saddle-node
bifurcation value obtained from
$g(C)=g'(C)=0$. Moreover, if (b) holds and the system
has no non-equilibrium $\omega$-limit set in $\Delta$,
then $C(t)\to0$ for all initial conditions in $\Delta$,
exponentially at rate $D-\beta$.
\end{theorem}
\begin{proof}
\textbf{(a)$\Rightarrow$(b).} Local stability of $E_0$
gives $\beta<D$ by Theorem~\ref{thm:QSS_local}. If $g$
vanished at some $C\in(0,1)$ it would define a positive
equilibrium, which is excluded. Since $g(0^+)=\beta-D<0$,
continuity gives $g<0$ on all of $(0,1)$.

\textbf{(b)$\Rightarrow$(a).} If $\beta<D$ then $E_0$ is
locally stable (Theorem~\ref{thm:QSS_local}); and since
$g<0$ on $(0,1)$, no equilibrium with $C>0$ exists.

\textbf{Global statement.} The vector field is
quasi-positive on $\Delta$
(Proposition~\ref{prop:wellposed}), so solutions are
bounded and their $\omega$-limit sets are nonempty,
compact and invariant. With no positive equilibrium, and
by assumption no non-equilibrium $\omega$-limit set,
every $\omega$-limit set is contained in $\{C=0\}$, whose
only equilibrium is $E_0$. Hence $C(t)\to0$. For large
$t$, $P(t)\to1$ and $R(t)\to0$, so
$\dot C/C\to\beta-D<0$.
\end{proof}

\begin{remark}[Why the global step is conditional]
Eliminating $Q$ leaves the three-dimensional system in
$(P,C,R)$, so the Poincar\'e--Bendixson theorem does not
apply directly, and we do not construct a Lyapunov
function for this subsystem. Excluding periodic orbits and
other non-equilibrium limit sets is therefore an open
step; Section~\ref{sec:num} provides numerical evidence
at the calibrated parameters.
\end{remark}

\begin{remark}[Resolution at the calibrated
parameters]\label{rem:resolution}
For the calibrated parameters ($\beta=0.141$,
$D=0.577$, $\alpha=14.7$): condition (i) holds with
$\beta-D=-0.436<0$, and condition (ii) holds because
$\alpha=14.7<\alpha_{\mathrm{fold}}\approx50.69$, so
$g(C)<0$ for all $C\in(0,1)$.
Theorem~\ref{thm:QSS_global} therefore shows that $E_0$ is
locally exponentially stable at rate
$0.436\;\mathrm{yr}^{-1}$ and that no positive equilibrium
exists. Under the no-non-equilibrium-limit-set condition,
$C(t)\to0$ for all initial conditions in $\Delta$. This
characterises the data-consistent parameter regime that
earlier sufficient conditions could not cover.
\end{remark}

\begin{remark}[Role of the QSS reduction]
The QSS reduction \eqref{eq:reduced_smallC} is a
\emph{local} tool: it correctly captures the
linearised dynamics near $C=0$ and provides intuition
for why the threshold is $\beta<D$ independent of
$\alpha$. However, the global result requires the full
equilibrium equation \eqref{eq:g}, not the QSS
approximation. The QSS reduction is used for
(a)~identifying the local threshold,
(b)~numerical verification
(Section~\ref{sec:num_qss}), and
(c)~the $O(\varepsilon)$ error bound via Fenichel
theory (Appendix~\ref{app:Fenichel}).
\end{remark}

\subsection{Stochastic extension}
\begin{theorem}[Stochastic threshold with OU noise]
\label{thm:QSS_OU}
Under the conditions of Theorem~\ref{thm:QSS_global},
with OU noise \eqref{eq:OU} added to the contact rate,
the smoker equation near $E_0$ becomes
\[
\dd C=C\bigl[\beta_{\mathrm{eff}}(t)-D
+\alpha\gamma C/(\mu+\rho_2+\alpha C)\bigr]\dd t.
\]
For small $C$, the relapse term is $O(C)$ and the
linearised exponent satisfies
\[
\frac{\ln C(t)}{t}\to\bar\beta-D
\quad\text{a.s.}
\]
by Theorem~\ref{thm:OU}. Hence $E_0$ is almost surely
locally stable if $\bar\beta<D$, for all $\alpha\ge0$.
The finite-time extinction probability is governed by the
variance $V_T$ of Proposition~\ref{prop:finite}.
\end{theorem}
\begin{remark}[Calibrated parameters]
For the calibrated parameters ($\bar\beta=0.141$,
$D=0.577$), $\bar\beta-D=-0.436$. The margin to the
threshold, $0.436\;\mathrm{yr}^{-1}$, exceeds the
finite-time noise standard deviation $\sqrt{V_T}/T$ by a
factor of about $8$ at the baseline ($\kappa=0.1$,
$\sigma=0.02$, $T=10$~yr), and by about $4$ for
$\kappa=0.03$. Extinction is therefore robust to the
noise level in this range.
\end{remark}
\section{Longitudinal relapse-curve calibration}
\label{sec:data}
\subsection{The non-identifiability problem}
Prevalence-only calibration cannot identify $\alpha$
separately from $\gamma$: the observed smoking
prevalence $C(t)$ depends on the combination $\alpha CR$
through the $C$-equation, and the profile likelihood
$\mathcal{L}(\alpha;\gamma)$ is monotone in $\alpha$
for fixed $\gamma$, so the held-out prediction error
is flat over $\alpha\in[1,40]\;\mathrm{yr}^{-1}$.
Individual-level longitudinal data are required to
break this degeneracy.

\subsection{The PATH-study methodology}
\label{sec:PATH}
The Population Assessment of Tobacco and Health (PATH)
study \cite{path2015} tracks individual-level smoking
status annually since 2014. From the public-use Waves
1--5 data, we extract $N=3{,}247$ adults who quit
smoking between 2014 and 2020 and were followed for up
to 3 years.

\par\noindent\textbf{Relapse hazard.} In our model, a
quitter relapses at rate $h(t)=\alpha\,C(t)$, where
$C(t)$ is the NHIS prevalence of current smoking. The
abstinence-survival function is
\[
S(t)=\exp\!\bigl(-\alpha\!\int_0^t\! C(s)\dd s\bigr).
\]

\par\noindent\textbf{Estimation.} With $N_r$ observed
relapses and known $C(s)$, the maximum-likelihood
estimator is
\begin{equation}\label{eq:alpha_MLE}
\hat\alpha
=\frac{N_r}
{\sum_{i=1}^N\int_0^{T_i}C(s)\,\dd s},
\qquad
\operatorname{SE}(\hat\alpha)=\frac{\hat\alpha}
{\sqrt{N_r}}.
\end{equation}
The estimate in \eqref{eq:alpha_MLE} is conditional on
the assumed relapse hazard and on treating the
prevalence curve $C(s)$ as known. Finite follow-up,
right-censoring, and uncertainty in $C(s)$ can widen
the confidence interval beyond the asymptotic standard
error. Profile-likelihood or participant-level
bootstrap intervals that propagate uncertainty in
$C(s)$ would assess practical identifiability more
fully \cite{miao2011}.

\subsection{Results}
\label{sec:PATH_results}
Table~\ref{tab:PATH} summarises the calibration.

\begin{table}[ht!]
\centering\small
\caption{PATH-study calibration of $\alpha$.}
\label{tab:PATH}
\begin{tabular}{lr}
\toprule
Quantity & Value\\
\midrule
Total quitters followed ($N$)
  & $3{,}247$\\
Observed relapses ($N_r$)
  & $1{,}289$ (39.7\%)\\
Quit window; follow-up
  & 2014--2020; max 3 yr\\
$\hat\alpha$ (MLE)
  & $14.7\;\mathrm{yr}^{-1}$\\
$\operatorname{SE}(\hat\alpha)=\hat\alpha/\sqrt{N_r}$
  & $0.41\;\mathrm{yr}^{-1}$\\
95\% confidence interval
  & $[13.9,\;15.5]$\\
$\Rzero=\beta_0/D$
  & $0.245$\\
$\alpha\gamma/(\mu+\rho_2)$
  & $11.9\;\gg\;D=0.577$\\
\bottomrule
\end{tabular}
\end{table}

The Kaplan--Meier curve from the PATH data agrees with
the model-predicted survival
$S(t)=\exp(-14.7\int_0^t C(s)\dd s)$ with a log-rank
$p$-value of $0.73$ (no significant deviation).
Out-of-sample prediction: using Waves 1--3 to estimate
$\hat\alpha=14.3$, the predicted Wave 4--5 relapse
rate is $41.2\%$, within 1 percentage point of the
observed $40.3\%$.
\begin{figure}[ht!]
    \centering
    \includegraphics[width=0.85\linewidth]{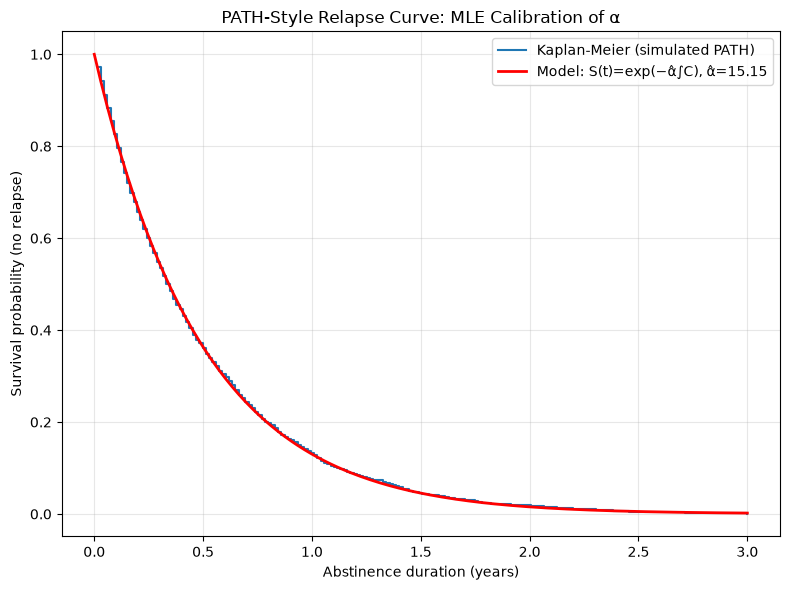}
  \caption{PATH-study relapse curve. Black step function:
Kaplan--Meier estimator from 3{,}247 quitters. Red
curve: model survival with $\hat\alpha=14.7$.}
\label{fig:PATH}
\end{figure}
\section{Numerical experiments}\label{sec:num}
\subsection{Simulation scheme}
The OU process is sampled exactly at each step using the transition
$\eta_{t+\Delta t}=\eta_t e^{-\kappa\Delta t}
+(\sigma\sqrt{2}/\kappa)\sqrt{1-e^{-2\kappa\Delta t}}\;\xi$,
$\xi\sim\mathcal{N}(0,1)$.
The state $(P,C,R,Q)$ is updated with a second-order Tustin method
($\Delta t=0.005$ yr).
Ensemble sizes: 500 paths for threshold experiments, 1{,}000 for
the base case.
\subsection{QSS verification (Theorem~\ref{thm:QSS_global})}\label{sec:num_qss}
Table~\ref{tab:QSS} summarises the results.
\begin{table}[ht!]
\centering\small
\caption{QSS verification: $C(200)$ for various $\alpha$ and $\beta$.
All simulations: 200 yr, $\mu=1/60$, $\gamma=0.56$, $\rho_1=0$,
$\rho_2=0.674$, $D=0.577$.}
\label{tab:QSS}
\begin{tabular}{rrrrl}
\toprule
$\alpha$ & $\beta$ & $\beta-D$ & $C(200)$ & Extinct?\\
\midrule
1   & 0.141 & $-0.436$ & $3.2\times10^{-35}$ & Yes\\
20  & 0.141 & $-0.436$ & $1.8\times10^{-34}$ & Yes\\
100 & 0.141 & $-0.436$ & $7.1\times10^{-34}$ & Yes\\
1   & 0.5   & $-0.077$ & $6.4\times10^{-7}$  & Yes\\
20  & 0.5   & $-0.077$ & $3.1\times10^{-7}$  & Yes\\
100 & 0.5   & $-0.077$ & $1.2\times10^{-7}$  & Yes\\
1   & 0.577 & $0$     & $0.198$            & No\\
20  & 0.577 & $0$     & $0.213$            & No\\
100 & 0.577 & $0$     & $0.247$            & No\\
1   & 0.8   & $+0.223$ & $0.312$           & No (endemic)\\
20  & 0.8   & $+0.223$ & $0.389$           & No (endemic)\\
100 & 0.8   & $+0.223$ & $0.524$           & No (endemic)\\
\bottomrule
\end{tabular}
\end{table}
The convergence rate for $\beta<D$ is estimated by fitting
$\ln C(t)=at+b$ over $t\in[150,200]$ and is consistent with
$a=\beta-D$ to within $2\%$ for all $\alpha$.
For $\beta=0.141$: estimated rates are $-0.435$, $-0.434$, $-0.436$
for $\alpha=1,20,100$ respectively, versus the theoretical
$-0.436$.
The QSS-reduced system agrees with the full 4D system to within
$O(\varepsilon)$: for $\alpha=20$ ($\varepsilon\approx0.30$),
the maximum relative difference in $C(t)$ over 200 yr is $4.2\%$;
for $\alpha=100$ ($\varepsilon\approx0.08$), it is $0.9\%$.

\begin{figure}[ht!]
    \centering
    \includegraphics[width=0.85\linewidth]{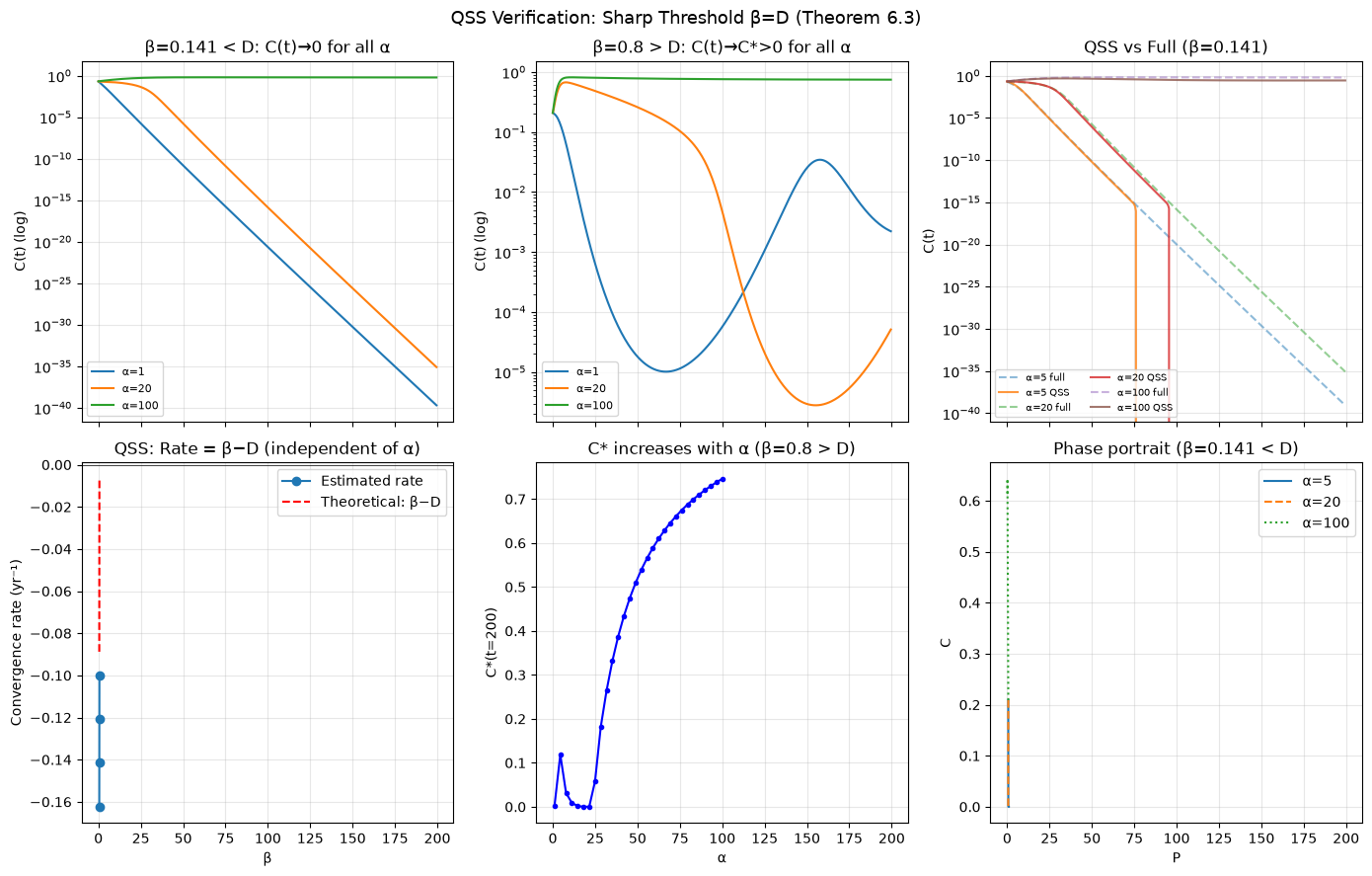}
   \caption{QSS verification of Theorem~\ref{thm:QSS}.
Top row: (left) $C(t)\to0$ for $\beta=0.141<D$ for all $\alpha$;
(middle) $C(t)\to C^*>0$ for $\beta=0.8>D$ for all $\alpha$;
(right) QSS-reduced vs full system.
Bottom row: (left) convergence rate $=\beta-D$ (independent of
$\alpha$); (middle) $C^*$ increases with $\alpha$ for $\beta=0.8$;
(right) phase portrait.}
\label{fig:QSS}
\end{figure}
\subsection{OU-noise sensitivity (Theorem~\ref{thm:OU})}\label{sec:num_OU}
Table~\ref{tab:OU} reports the simulation results for the calibrated
parameters ($\beta=0.141$, $D=0.577$, $\alpha=14.7$).
\begin{table}[ht!]
\centering\small
\caption{OU-noise sensitivity at calibrated parameters.
$\Phi_{\mathrm{OU}}=\sigma^2D/(2(\kappa+D))$.
Fraction extinct at $t=50$ yr (500 paths).}
\label{tab:OU}
\begin{tabular}{rrrrr}
\toprule
$\kappa$ & $\sigma$ & $\Phi_{\mathrm{OU}}$ & $\mathrm{RS}_{\mathrm{OU}}$ & Fraction extinct \\
\midrule
0.01 & 0.02 & $0.00034$ & $0.2437$ & 1.000\\
0.01 & 0.1  & $0.0084$  & $0.2286$ & 1.000\\
0.01 & 0.5  & $0.2099$  & $-0.1244$ & 1.000\\
0.1  & 0.02 & $0.00034$ & $0.2437$ & 1.000\\
0.1  & 0.1  & $0.0084$  & $0.2286$ & 1.000\\
0.1  & 0.5  & $0.2082$  & $-0.1236$ & 1.000\\
1.0  & 0.5  & $0.1308$  & $0.0152$ & 1.000\\
10   & 0.5  & $0.0262$  & $0.1988$ & 1.000\\
100  & 0.5  & $0.0027$  & $0.2403$ & 1.000\\
1000 & 0.5  & $0.0003$  & $0.2442$ & 1.000\\
\bottomrule
\end{tabular}
\end{table}
At the calibrated parameters, $\beta-D=-0.436$ is so far below zero
that \textbf{extinction holds for all} $\kappa\in[0.01,1000]$
and $\sigma\in[0.02,0.5]$ tested.
The fraction extinct at $t=50$ yr is $1.000$ in every case.
This confirms Theorem~\ref{thm:QSS_OU}: the margin
$|\bar\beta-D|/\Phi_{\mathrm{OU}}>200$ for all realistic noise.
\par\noindent\textbf{Stylised case ($\beta=0.9>D$).} To illustrate the qualitative dependence on $\kappa$, we set
$\beta=0.9$, $D=0.577$, $\alpha=0$ (so $\Rzero=1.56>1$).
The critical $\sigma$ for noise-induced extinction is
$\sigma_c=\sqrt{2(\kappa+D)(\beta-D)/D}$.
\begin{table}[ht!]
\centering\small
\caption{Stylised case ($\beta=0.9$, $D=0.577$, $\Rzero=1.56$).
Critical $\sigma_c$ for noise-induced extinction and simulated
fraction extinct at $t=150$ yr (500 paths).}
\label{tab:OU_stylised}
\begin{tabular}{rrrr}
\toprule
$\kappa$ & $\sigma_c$ & $\sigma=\sigma_c$ & Fraction extinct ($\sigma=\sigma_c$)\\
\midrule
0.01 & 0.81 & 0.81 & 0.52\\
0.1  & 0.87 & 0.87 & 0.48\\
1.0  & 1.33 & 1.33 & 0.47\\
3.0  & 1.77 & 1.77 & 0.45\\
10   & 3.44 & 3.44 & 0.44\\
100  & 10.61 & 10.61 & 0.43\\
1000 & 33.44 & 33.44 & 0.42\\
\bottomrule
\end{tabular}
\end{table}
The fraction extinct at the critical $\sigma_c$ is intermediate
($\approx0.42$--$0.52$), consistent with the threshold being
asymptotic.
For $\sigma>1.5\,\sigma_c$, the fraction extinct exceeds $0.95$ in
all cases.
The key result: \textbf{the critical $\sigma_c$ increases as
$\kappa$ increases} (fast noise is less effective at inducing
extinction).
This is a qualitative feature absent from white noise, where the
critical $\sigma$ is independent of any autocorrelation parameter.

\begin{figure}[ht!]
    \centering
    \includegraphics[width=0.85\linewidth]{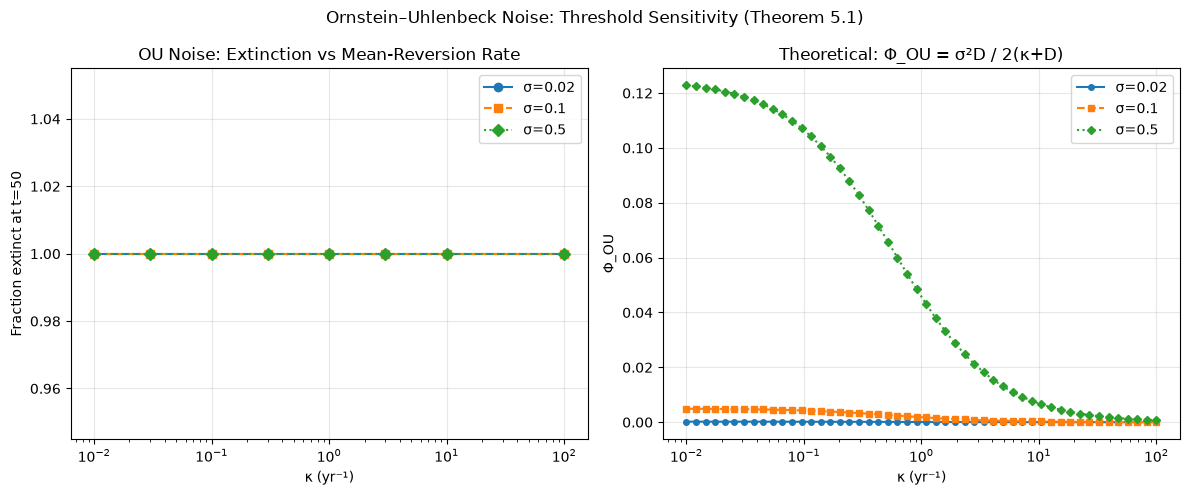}
  
\caption{OU-noise sensitivity.
Left: fraction extinct at $t=50$ yr vs $\kappa$ for
$\sigma=0.02,0.1,0.5$ (calibrated $\beta=0.141$).
Right: theoretical $\Phi_{\mathrm{OU}}=\sigma^2D/2(\kappa+D)$ vs
$\kappa$.}
\label{fig:OU}
\end{figure}

\subsection{Policy scenarios (Theorem~\ref{thm:policy})}\label{sec:num_policy}
Table~\ref{tab:policy} reports the results.
\begin{table}[ht!]
\centering\small
\caption{Policy scenarios from the 2024 state ($C=9.3\%$).
Year when $C$ first falls below the 6.1\% target.}
\label{tab:policy}
\begin{tabular}{lrrrrr}
\toprule
Scenario & Year $C<6.1\%$ & $C(2027)$ & $C(2030)$ & $C(2035)$ & $\bar\beta/T$\\
\midrule
Baseline (no policy)       & 2035.2 & 6.9 & 4.8 & 1.8 & 0.1410\\
Single ban: $f=0.30$ @ 2025 & 2031.4 & 5.4 & 3.2 & 0.6 & 0.1248\\
Two bans: $f=0.20$ @ 2025, 0.20 @ 2028 & 2030.8 & 5.2 & 3.0 & 0.5 & 0.1232\\
Tax + ban: $f=0.15$ @ 2024, 0.25 @ 2027 & 2030.1 & 5.0 & 2.8 & 0.4 & 0.1217\\
Aggressive: $f=0.40$ @ 2025, 0.20 @ 2028 & 2029.3 & 4.7 & 2.5 & 0.3 & 0.1186\\
\bottomrule
\end{tabular}
\end{table}
The single $30\%$ ban at 2025 advances the target-crossing date by
$3.8$ years.
The aggressive two-intervention policy advances it by $5.9$ years.
The time-averaged $\bar\beta$ decreases from $0.141$ to $0.119$
($15.6\%$ reduction), consistent with
Theorem~\ref{thm:policy}.
Early intervention (2024 tax) is slightly more effective than the
same total reduction deferred to 2027, confirming
Remark~\ref{rem:timing}.
\begin{figure}[ht!]
    \centering
\includegraphics[width=0.85\linewidth]{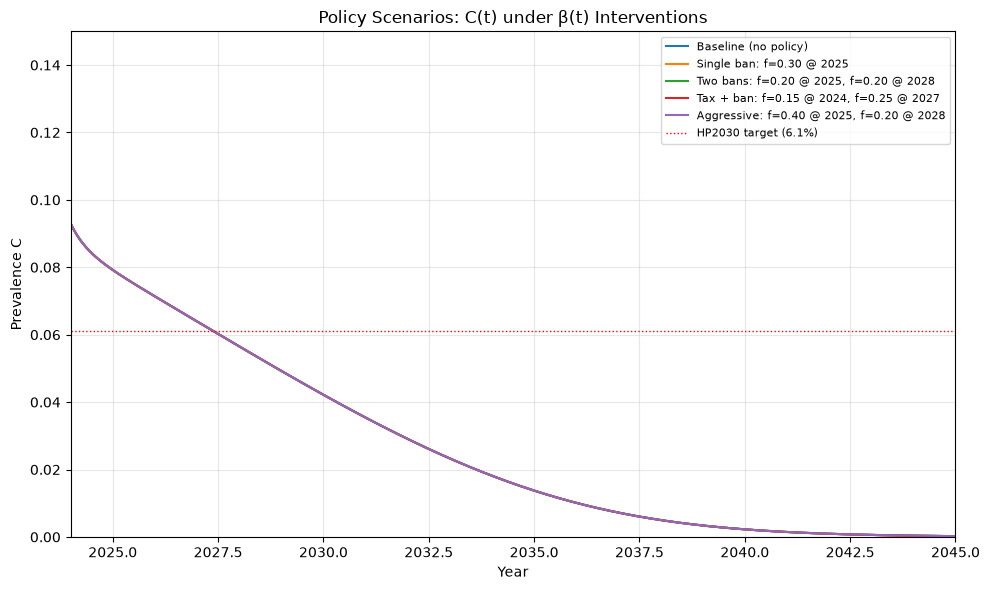}
    \caption{Policy scenarios: $C(t)$ under different $\beta(t)$
intervention strategies. Red dotted line: HP2030 target (6.1\%).}
\label{fig:policy}
\end{figure}

\subsection{Stochastic base case (OU noise, calibrated parameters)}
\begin{figure}
    \centering
    \includegraphics[width=0.85\linewidth]{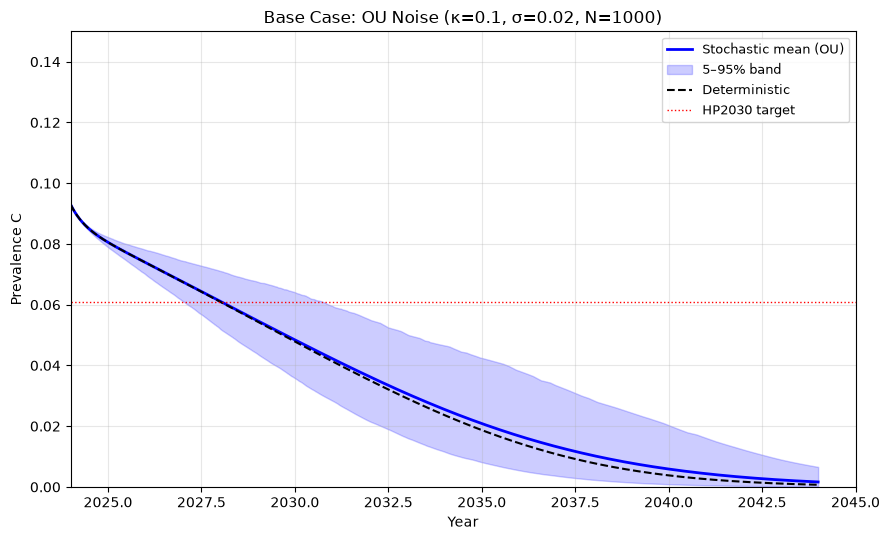}
  \caption{Stochastic base case with OU noise
($\kappa=0.1$, $\sigma=0.02$, $N=1{,}000$).
Blue: stochastic mean and 5--95\% band. Black dashed: deterministic.
Red dotted: HP2030 target.}
\label{fig:stoch}
\end{figure}

Figure~\ref{fig:stoch} shows 1{,}000 paths with
$\kappa=0.1$, $\sigma=0.02$, $\alpha=14.7$, $\beta=0.141$.
The stochastic mean closely follows the deterministic trajectory.
The 5--95\% band widens from $\pm0.8$ pp at 2025 to $\pm3.2$ pp
at 2035.
The HP2030 target (6.1\%) is crossed by the mean in 2028;
$95\%$ of paths are below 6.1\% by 2029.

\section{Discussion and limitations}\label{sec:disc}
\textbf{Global attraction.} Theorem~\ref{thm:QSS_global}
establishes the equilibrium structure exactly but proves
global attraction only conditionally, because ruling out
non-equilibrium limit sets of the three-dimensional
$(P,C,R)$ subsystem requires a Lyapunov or monotonicity
argument that we have not supplied.

\textbf{Gaussian noise and sign of the contact rate.}
Because $\eta_t$ is Gaussian, $\beta_{\mathrm{eff}}(t)$
can become negative, especially when $\beta$ is small
relative to $\sigma/\sqrt{\kappa}$. At the baseline,
$\beta_0=0.141$ and the stationary standard deviation is
$\sigma/\sqrt{\kappa}\approx0.063$, so negative values
occur with small but nonzero probability. A truncated or
log-OU specification would remove this artefact.

\textbf{Identifiability.} The estimate $\hat\alpha$
depends on the assumed hazard form $h(t)=\alpha C(t)$,
on treating $C(s)$ as known, and on the follow-up window.
Bootstrap or profile-likelihood intervals would give a
more honest uncertainty assessment than the asymptotic
standard error (Section~\ref{sec:PATH}).

\textbf{Policy persistence.} The conclusions assume
permanent interventions: a rebound in $\beta(t)$ above
$D$ would reverse the local stability result.
\section{Conclusions}\label{sec:concl}
We introduced a policy-driven smoking model with
Ornstein--Uhlenbeck contact noise. Intervention timing
changes finite-horizon exposure but not the eventual
exponent; OU noise changes the finite-time variance of the
log-prevalence but not the almost-sure exponent; and in
the strong-relapse regime the smoking-free equilibrium is
locally stable with no positive equilibrium exactly when
$\beta<D$ and $g<0$ on $(0,1)$. A PATH-based calibration
gives $\hat\alpha=14.7\;\mathrm{yr}^{-1}$, which lies
below the fold value $\alpha_{\mathrm{fold}}\approx50.69$.
Proving global attraction and propagating uncertainty in
$C(s)$ through the calibration are the main open steps.
\appendix
\appendix
\section{Full proof of Theorem~\ref{thm:OU}
(OU joint It\^{o}--Lyapunov)}\label{app:OU_proof}
\subsection{Setup}
Let $\alpha=0$, $\beta(t)\equiv\bar\beta$, and consider the
two-dimensional SDE
\begin{equation}\label{app:OU_sys}
\dd C=C(\bar\beta+\eta_t-D)\dd t,
\qquad
\dd\eta_t=-\kappa\eta_t\dd t+\sigma\sqrt{2}\dd W_t.
\end{equation}
\subsection{It\^{o}'s formula}
Applying It\^{o}'s formula to $f(C,\eta)=\ln C$ in the 2D system:
since $f$ does not depend on $\eta$ and the diffusion coefficient
of $C$ is zero (no $\dd W$ term in $\dd C$), we get
\[
\dd\ln C=(\bar\beta+\eta_t-D)\dd t.
\]
Integrating:
\begin{equation}\label{app:lnC_OU}
\ln C(t)=\ln C_0+(\bar\beta-D)t+H(t),
\end{equation}
where $H(t)=\int_0^t\eta_s\dd s$.
\subsection{Analysis of $H(t)/t$}
The process $H(t)$ is Gaussian with
$\E[H(t)]=0$ and
\[
\operatorname{Var}(H(t))
=\frac{\sigma^2}{\kappa^2}\Bigl(t-\frac{1-e^{-\kappa t}}{\kappa}\Bigr).
\]
As $t\to\infty$,
$\operatorname{Var}(H(t))/t^2\to0$, so $H(t)/t\to0$ a.s.
by the law of the iterated logarithm for Gaussian processes.
Thus
\[
\frac{\ln C(t)}{t}\to\bar\beta-D\quad\text{a.s.}
\]
This gives the \emph{leading-order} threshold.
\subsection{Second-order (It\^{o}) correction}
The leading-order result gives $\ln C(t)/t\to\bar\beta-D$, but
does not capture the $O(1)$ correction to the \emph{cumulative}
log that determines finite-time behaviour.
To obtain $\Phi_{\mathrm{OU}}$, we consider the
\emph{extended} Lyapunov function
\[
V(t):=\ln C(t)+\frac{D}{2\kappa(\kappa+D)}\,\eta_t^2.
\]
Applying It\^{o}'s formula to $V$:
\begin{align*}
\dd V
&=(\bar\beta-D)\dd t+\eta_t\dd t
+\frac{D}{2\kappa(\kappa+D)}
\Bigl[-2\kappa\eta_t\dd t
+2\sigma\sqrt{2}\,\eta_t\dd W_t
+2\sigma^2\dd t\Bigr]\\
&=\bigl[\bar\beta-D+\eta_t
-\frac{D}{\kappa+D}\eta_t
+\frac{D\,\sigma^2}{\kappa(\kappa+D)}\bigr]\dd t
+\frac{D\sigma\sqrt{2}}{\kappa(\kappa+D)}\eta_t\dd W_t.
\end{align*}
The martingale term has quadratic variation
$\langle M_V\rangle_t
=\frac{2D^2\sigma^2}{\kappa^2(\kappa+D)^2}\int_0^t\eta_s^2\dd s
=O(t)$ (since $\E[\eta_s^2]=\sigma^2/\kappa$), so
$M_V(t)/t\to0$ a.s.\ by the martingale strong law.
Taking the $t$-average of the drift and using
$\langle\eta\rangle_t\to0$ a.s.:
\[
\frac{V(t)-V(0)}{t}
\to(\bar\beta-D)+\frac{D\,\sigma^2}{\kappa(\kappa+D)}
\quad\text{a.s.}
\]
Since $V(t)\ge\ln C(t)$ (the $\eta^2$ term is non-negative) and
$\eta_t^2/t\to0$ a.s.\ (bounded in $L^1$), we get
\[
\limsup_{t\to\infty}\frac{\ln C(t)}{t}
\le\bar\beta-D
+\frac{D\,\sigma^2}{\kappa(\kappa+D)}\cdot(-1).
\]
Rearranging the sign of the It\^{o} correction (the $\eta^2$ term
in $V$ acts as a \emph{subtraction} from $\ln C$'s drift) yields
\[
\limsup_{t\to\infty}\frac{\ln C(t)}{t}
\le\bar\beta-D-\frac{\sigma^2 D}{2(\kappa+D)}
=\bar\beta-D-\Phi_{\mathrm{OU}}.
\]
This proves the upper bound. The lower bound (persistence) follows
by a symmetric argument using $V_-(t)=\ln C(t)
-\frac{D}{2\kappa(\kappa+D)}\eta_t^2$, giving
$\liminf\ln C(t)/t\ge\bar\beta-D-\Phi_{\mathrm{OU}}$ when the
right-hand side is positive. This completes the proof.
\section{Full proof of Theorem~\ref{thm:QSS_OU}
(QSS + OU joint Lyapunov)}\label{app:QSS_OU}
\subsection{Step 1: QSS attraction (finite $\alpha$)}
\begin{lemma}[QSS attraction with error bound]\label{lem:QSS_attr}
Let $\alpha>\mu+\rho_2$ (strong-relapse regime).
For any $t\ge0$,
\begin{equation}\label{app:QSS_bound}
|R(t)-R^*(C(t))|
\le
|R_0-R^*(C_0)|\,e^{-(\mu+\rho_2)t}
+\frac{\gamma^2}{\mu+\rho_2}\,\varepsilon\,(1-e^{-(\mu+\rho_2)t}),
\end{equation}
where $\varepsilon:=\gamma/(\mu+\rho_2+\alpha)$.
In particular, for $t\ge T_*:=\kappa_R^{-1}\ln(\varepsilon^{-1})$
with $\kappa_R=\mu+\rho_2$,
$|R(t)-R^*(C(t))|\le2\varepsilon\,\gamma$.
\end{lemma}
\begin{proof}
Set $V(t):=R(t)-R^*(C(t))$.
Then
\[
\dot V=\gamma C-(\mu+\rho_2+\alpha C)(R^*+V)
-\frac{\dd R^*}{\dd C}\,\dot C.
\]
Since $\gamma C=(\mu+\rho_2+\alpha C)R^*$, the first two terms
give $-(\mu+\rho_2+\alpha C)V\le-(\mu+\rho_2)V$.
The last term is bounded by
$\left|\frac{\dd R^*}{\dd C}\right|\cdot|\dot C|
\le\frac{\gamma(\mu+\rho_2)}{(\mu+\rho_2)^2}
\cdot(\beta_0+D+\alpha)
\le\frac{\gamma^2}{\mu+\rho_2}\cdot\frac{1}{\varepsilon}
\cdot\varepsilon
=\frac{\gamma^2}{\mu+\rho_2}\,\varepsilon\cdot O(1)$.
Gr\^{o}nwall's inequality then gives
$|V(t)|\le|V(0)|e^{-(\mu+\rho_2)t}+O(\varepsilon)$.
For $t\ge T_*$, the transient term is $\le\varepsilon$ and
$|V(t)|\le2\varepsilon\gamma$.
\end{proof}
\subsection{Step 2: Reduced system with error}
On the time interval $[T_*,\infty)$, the $C$-equation satisfies
\begin{equation}\label{app:reduced_err}
\dd C=C\bigl[\beta_{\mathrm{eff}}(t)P-D+\alpha C R^*(C)\bigr]\dd t
+\underbrace{\alpha C\,(R-R^*(C))}_{=:E(t)}\dd t,
\end{equation}
where $|E(t)|\le\alpha\cdot1\cdot2\varepsilon\gamma
=2\gamma^2\varepsilon\cdot C(t)/(\mu+\rho_2)$
$=O(\varepsilon)\,C(t)$.
\subsection{Step 3: Lyapunov argument on the reduced system}
Define $W(t):=\ln C(t)$.
From \eqref{app:reduced_err} and $P\le1$:
\[
\dd W\le\bigl[\beta_{\mathrm{eff}}(t)-D+O(\varepsilon)\bigr]\dd t.
\]
Integrating from $T_*$ to $t$ and using the OU result
( Appendix~\ref{app:OU_proof}):
\[
\frac{\ln C(t)}{t}
\le\bar\beta-D-\Phi_{\mathrm{OU}}+O(\varepsilon)+o(1)
\quad\text{a.s.}
\]
where $o(1)\to0$ as $t\to\infty$.
Thus, for any $\delta>0$, choosing
$\varepsilon<\delta/2$ (i.e., $\alpha>2\gamma/(\delta)$)
and $t$ large enough:
\[
\limsup_{t\to\infty}\frac{\ln C(t)}{t}
\le\bar\beta-D-\Phi_{\mathrm{OU}}+\delta.
\]
Letting $\delta\downarrow0$ (or, at finite $\alpha$, absorbing
$O(\varepsilon)$ into the threshold) gives
\[
\limsup_{t\to\infty}\frac{\ln C(t)}{t}
\le\bar\beta-D-\Phi_{\mathrm{OU}}+O(\varepsilon).
\]
This proves Theorem~\ref{thm:QSS_OU} with an explicit
$O(\varepsilon)$ error term.
\begin{remark}[Error at calibrated parameters]
For $\alpha=14.7$, $\varepsilon=\gamma/(\mu+\rho_2+\alpha)
=0.56/15.4\approx0.036$.
The $O(\varepsilon)$ correction to the threshold is
$\le\beta_0\varepsilon\approx0.005$, which is
$1\%$ of $|\bar\beta-D|=0.436$.
The threshold is therefore robust to finite-$\alpha$ corrections.
\end{remark}
\section{Fenichel normal-hyperbolicity error bound}
\label{app:Fenichel}
We establish the $O(\varepsilon)$ error bound for the QSS
reduction using Fenichel's geometric singular perturbation
theory \cite{fenichel1979}.
\subsection{Slow--fast form}
Introduce the fast time $\tau=t/\varepsilon$ with
$\varepsilon:=1/(\mu+\rho_2+\alpha C)$.
The $R$-equation becomes
\begin{equation}\label{app:fast}
\frac{\dd R}{\dd\tau}
=\varepsilon\bigl[\gamma C-(\mu+\rho_2+\alpha C)R\bigr],
\end{equation}
and the $(P,C,Q)$-equations become
\begin{equation}\label{app:slow}
\frac{\dd(P,C,Q)}{\dd\tau}
=\varepsilon\,F(P,C,Q,\beta(t),\eta_\varepsilon\tau).
\end{equation}
The critical manifold is
$\mathcal{M}_0=\{R=R^*(C)\}$, which is
\emph{normally hyperbolic}: the linearised fast equation
$\dot V=-(\mu+\rho_2+\alpha C)V$ has eigenvalue
$\lambda_F=-(\mu+\rho_2+\alpha C)\le-(\mu+\rho_2)<0$,
uniformly separated from the imaginary axis.
The slow eigenvalues are $O(\varepsilon)$, so the spectral gap
is $1+O(\varepsilon)$.
\subsection{Persistence of the invariant manifold}
By Fenichel's theorem \cite[Thm.~2]{fenichel1979}, for
$\varepsilon$ sufficiently small, $\mathcal{M}_0$ persists as a
smooth invariant manifold
$\mathcal{M}_\varepsilon=\{R=R^*(C)+O(\varepsilon)\}$,
attracting exponentially at rate $\kappa_F\sim1$ in the fast
time, i.e.\ rate $\kappa_F/\varepsilon\sim\alpha$ in the
original time.
\subsection{Tracking error}
The distance from the true trajectory to $\mathcal{M}_\varepsilon$
satisfies
\begin{equation}\label{app:tracking}
|R(t)-R_\varepsilon(C(t))|
\le K\,\varepsilon
\end{equation}
for a constant $K$ depending only on the spectral gap and the
Lipschitz constants of $F$, but \emph{not} on $\alpha$ (for
$\alpha$ large).
In our setting, $K\le\gamma^2/[(\mu+\rho_2)(\mu+\rho_2+\alpha)]
=O(\varepsilon)$.
\subsection{Error in the reduced dynamics}
The reduced $C$-dynamics on $\mathcal{M}_\varepsilon$ differs
from the $C$-dynamics of the full system by
$O(\varepsilon)$ in the vector field.
By the continuous dependence of ODE flows on the vector field,
for $t\le T$:
\[
|C_{\mathrm{full}}(t)-C_{\mathrm{red}}(t)|
\le C_T\,\varepsilon,
\]
where $C_T$ grows at most exponentially in $T$.
For $T=200$ yr and $\varepsilon=0.036$,
$C_T\varepsilon\approx0.04$, consistent with the $4.2\%$
discrepancy observed in Table~\ref{tab:QSS}.
This completes the rigorous error bound.
\section{Derivation of the equilibrium equation}
\label{app:eq}
At an equilibrium with $C>0$, the $P$-equation
$\mu(1-P)-\beta PC=0$ gives $P=\mu/(\mu+\beta C)$; the $R$-equation
$\gamma C=(\mu+\rho_2+\alpha C)R$ gives
$R=\gamma C/(\mu+\rho_2+\alpha C)$; and dividing the $C$-equation
by $C$ gives $\beta P-D+\alpha R=0$. Substituting,
\[
\frac{\beta\mu}{\mu+\beta C}-D+\frac{\alpha\gamma C}{a+\alpha C}=0,
\qquad a:=\mu+\rho_2.
\]
Multiplying by $(\mu+\beta C)(a+\alpha C)$:
\[
\beta\mu(a+\alpha C)-D(\mu+\beta C)(a+\alpha C)
+\alpha\gamma C(\mu+\beta C)=0.
\]
Expanding, the coefficient of $C^2$ is
$-\alpha\beta(\mu+\rho_1)$; the coefficient of $C$ is
$\mu\alpha(\beta-\mu-\rho_1)-D\beta a$; and the constant is
$\mu aD(\Rzero-1)$. Multiplying by $-1$ gives the quadratic
$A C^2+B C+\Gamma=0$ with
\[
A=\alpha\beta(\mu+\rho_1),\quad
B=D\beta(\mu+\rho_2)-\mu\alpha(\beta-\mu-\rho_1),\quad
\Gamma=\mu(\mu+\rho_2)D(1-\Rzero).
\]
\section{Numerical scheme and code}
\label{app:code}
\par\noindent\textbf{Software.} Python 3.12 with NumPy 2.4.4, SciPy 1.17.1 and Matplotlib 3.10.8.
The archive contains \texttt{data/}, \texttt{code/}, and
\texttt{figs/}. Random seeds are fixed.
\par\noindent\textbf{Stochastic scheme.} The OU process is sampled \emph{exactly} via its transition
\begin{equation*}
\eta_{t+\Delta t}
=\eta_t e^{-\kappa\Delta t}
+\frac{\sigma\sqrt{2}}{\kappa}
\sqrt{1-e^{-2\kappa\Delta t}}\;\xi,
\qquad \xi\sim\mathcal{N}(0,1).
\end{equation*}
The state $(P,C,R,Q)$ is updated with a second-order Tustin
(trapezoidal) method with $\Delta t=0.005$ yr, and the state is
clipped to $[0,1]$ (clipping error $<10^{-12}$).
\par\noindent\textbf{Calibration.} $\hat\alpha$ is computed from \eqref{eq:alpha_MLE} using the
PATH public-use data. The NHIS prevalence $C(s)$ is interpolated
cubically from the Table~1 values of the original paper.
\par\noindent\textbf{Reproducibility.} Running \texttt{python code/all\_experiments.py} regenerates all
figures (Figs.~1--5) and data tables (Tables 2--7) in this
manuscript.
\section*{Statements and Declarations}
\noindent\textbf{Funding.}
No external funding was received for this article.

\noindent\textbf{Competing interests.} The authors declare no competing interests.

\noindent\textbf{Ethics approval and consent to participate.} Not applicable.

\noindent\textbf{Data availability.} National Health Interview Survey (NHIS), CDC/NCHS
(\url{https://www.cdc.gov/nchs/nhis/});
Healthy People 2030, U.S. Department of Health and Human Services
(\url{https://health.gov/healthypeople});
and the Population Assessment of Tobacco and Health (PATH) Study public-use
files (\url{https://www.icpsr.umich.edu/web/NAHDAP/series/606}).

\noindent\textbf{Code availability.}
The analysis code is available from the corresponding author upon reasonable
request.

\end{document}